\documentclass{amsart}
\usepackage{amsmath,amssymb,amsthm}
\usepackage{mathrsfs, bm}%
\usepackage{hyperref,graphics,graphicx,float}
\usepackage[numbers,sort&compress]{natbib}
\bibpunct[, ]{[}{]}{,}{n}{,}{,}
\usepackage{xcolor}
\usepackage{booktabs}
\numberwithin{equation}{section}

\theoremstyle{plain}
\newtheorem{theorem}{Theorem}[section]
\newtheorem{lemma}[theorem]{Lemma}

\newtheorem{proposition}[theorem]{Proposition}

\theoremstyle{definition}

\theoremstyle{remark}

\usepackage{mathrsfs}
\usepackage{color}
\newcommand{\Pp}{\mathbb{P}}
\newcommand{\Qq}{\mathbb{Q}}

\newcommand{\E}{\mathbb{E}}
\newcommand{\R}{\mathbb{R}}
\newcommand{\1}{\mathbf{1}}
\newcommand{\dd}{\mathrm{d}}

\newcommand{\PRM}{\mu}
\newcommand{\tmuP}{\widetilde{\mu}^{\Pp}}
\newcommand{\tmuQ}{\widetilde{\mu}^{\Qq}}
\newcommand{\nuP}{\nu^{\Pp}}
\newcommand{\nuQ}{\nu^{\Qq}}

\title[Tail-Risk Analysis of Athena Autocalls]{Actuarial Tail-Risk Analysis of Athena Autocalls: Pricing, Stochastic Lifetime and Extreme Capital-Loss Risk}

\author[S.M. {Lalaoui Ben Cherif}]{Sidi Mohamed Lalaoui Ben Cherif}
\email{lalaoui.m@ucd.ac.ma}
\author[B. Elmansouri]{Badr Elmansouri}
\email{b.elmansouri@uca.ac.ma}
\author[M. Eddahbi]{Mhamed Eddahbi}
\email{meddahbi@ksu.edu.sa}

\address[1]{LARGESS Laboratory, National School of Commerce and Management, El Jadida, Chouaib Doukkali University, BP 122, Angle Avenue Ahmed Chaouki et Rue de Fés,  24000, El Jadida, Morocco}

\address[2]{LMSC Laboratory, National School of Applied Sciences of Marrakech (ENSA-M),  Cadi Ayyad University, BP 575, Avenue Abdelkrim Khattabi, 40000, Guéliz, Marrakech, Morocco}

\address[3]{Department of Mathematics, College of Science, King Saud University, P.O. Box 2455, Riyadh 11451, Saudi Arabia}

\subjclass[2020]{60H05, 60H30, 91G20, 91G70, 91G60}
\keywords{ Athena Autocalls, Structured Notes, Actuarial Tail Risk, Stochastic Lifetime, Stochastic Volatility, Tempered Pareto Jumps, Incomplete Markets, Equivalent Martingale Measures.}

\begin{document}

\begin{abstract}
	This paper develops a unified stochastic and actuarial framework for the
	analysis of Athena autocallable structured notes. An Athena autocall is not
	only a path-dependent pricing problem: its contractual structure combines
	discrete early-redemption decisions, a stochastic effective lifetime, and a
	conditional exposure to capital loss. This creates a natural asymmetry between
	the two tails of the underlying return distribution. Positive extreme movements
	primarily affect the probability of early redemption and hence the realized
	lifetime of the note, whereas negative extreme movements govern {protection-barrier} breaches and the severity of capital loss.
	
	To represent these mechanisms, we introduce a two-tail tempered-Pareto
	stochastic-volatility jump-diffusion (TTP--SVJD) framework. The model is
	specified jointly under the physical measure $\mathbb P$ and an equivalent
	martingale measure $\mathbb Q$. Rather than postulating the risk-neutral
	dynamics directly, we construct the passage from $\mathbb P$ to $\mathbb Q$
	through an explicit change of the Brownian drifts and the compensator of the
	marked jump process. This construction clarifies which model characteristics
	are preserved across measures and which may incorporate volatility and jump
	risk premia.
	
	The continuously distributed jump marks, together with stochastic volatility,
	lead naturally to market incompleteness, so that no-arbitrage alone does not
	identify a unique pricing measure. We therefore characterize a family of
	admissible equivalent martingale measures preserving the TTP--SVJD structure
	and discuss how market information may subsequently be used to select an
	economically relevant risk-neutral specification. The resulting framework
	provides a coherent link between arbitrage-free valuation and actuarial risk
	analysis, while maintaining the distinction between risk-neutral quantities
	and real-world measures of early redemption, effective lifetime, and extreme
	capital-loss risk. It also provides a direct foundation for subsequent
	market-based calibration and numerical implementation.
\end{abstract}

\maketitle

\section{Introduction}
Equity-linked structured notes have become an important segment of modern financial markets because they combine debt-like features with embedded derivative payoffs. Among these instruments, autocallable products are particularly popular because they offer investors conditional yield enhancement in exchange for exposure to the downside risk of one or several reference assets. Their growth has been documented in the structured-product literature: the autocall feature may terminate the product before contractual maturity when a predefined barrier condition is satisfied on an observation date, thereby reducing the expected maturity and effective duration of the note \cite{DengMallettMcCann2011}. More recent empirical work also emphasizes the increasing popularity of autocallables, while highlighting their structural complexity, the scarcity of long historical return series, and the difficulty of evaluating their long-term risk-return profile \cite{VanSteenis2025}.

Athena autocalls form a specific family of autocallable structured notes. Their payoff is governed by a finite sequence of observation dates, an automatic early-redemption condition, and a final protection mechanism. If the underlying performs sufficiently well at an observation date, the product is automatically redeemed and the investor receives the contractually specified redemption amount. If no early redemption occurs, the payoff at maturity depends on whether the underlying remains above a final protection barrier. Hence, the product is neither a standard bond nor a vanilla option. It is a path-dependent structured payoff with a discrete stopping mechanism and a conditional capital-loss exposure. This feature makes the contractual maturity different from the realized economic lifetime of the investment.

The central idea of this paper is that an Athena autocall should not be analyzed only through its initial model price. Its risk profile requires the joint study of four objects: the fair value, the probability of early redemption, the distribution of the effective lifetime, and the severity of capital loss in adverse scenarios. This is where the actuarial interpretation becomes essential. The positive tail of the underlying distribution may increase the probability of early redemption and shorten the exposure period, whereas the negative tail governs the probability and severity of capital loss at maturity. Thus, the same product transforms the two tails of the underlying return distribution into two distinct financial mechanisms:
\[
\text{positive tail} \ \longrightarrow \ \text{early redemption},
\qquad
\text{negative tail} \ \longrightarrow \ \text{extreme capital-loss risk}.
\]

The modelling of Athena autocalls requires a framework capable of jointly
representing path dependence, stochastic volatility, discontinuous price
movements, and asymmetric tail behaviour. The Black--Scholes model provides
the classical arbitrage-free benchmark \cite{BlackScholes1973}, but its
constant volatility, continuous sample paths, and Gaussian log-return
structure are too restrictive for a product whose payoff depends on discrete
observation dates, barrier events, and extreme movements of the underlying. Stochastic-volatility models, such as Heston's model \cite{Heston1993}, relax the constant-volatility assumption and provide a substantially richer description of volatility smiles, skewness, and time-varying uncertainty. However, the underlying price process remains continuous, so abrupt market moves and jump-driven barrier crossings are not represented explicitly. Jump-diffusion models address this limitation. Merton's model \cite{Merton1976} introduces discontinuous price movements, but the standard Gaussian specification of log-jump sizes does not provide independent and flexible control of the positive and negative tails. Kou's double-exponential model \cite{Kou2002} improves on this point by allowing asymmetric upward and downward jumps through distinct exponential decay parameters. Nevertheless, the exponential tail shape remains relatively restrictive when one wishes to represent more flexible extreme-move behaviour, and the basic Kou specification does not incorporate stochastic volatility. The Bates model \cite{Bates1996} combines stochastic volatility with jumps and therefore captures both time-varying volatility and discontinuous price movements within a unified pricing framework. Yet, in its standard specification, jump amplitudes are governed by a single parametric jump law, so the positive and negative tails are not independently parameterized with the degree of flexibility required here. More generally, jump-diffusion and exponential-Lévy models provide a flexible setting for representing non-Gaussian returns and discontinuous price movements
\cite{ContTankov2004,Tankov2004}, but the contractual asymmetry of Athena autocalls calls for a specification in which the two tails can be modelled separately.

For Athena autocalls, this requirement is not merely statistical. The contractual payoff assigns different economic roles to the two tails of the underlying return distribution. Upward extreme movements primarily affect the probability of crossing the autocall level at an observation date and therefore the distribution of the effective lifetime of the note. Downward extreme movements mainly determine the probability of breaching the final protection barrier and the severity of capital loss. This distinction is especially important for autocallable products, whose valuation is strongly affected by path dependence, barrier events, and the dynamics of the volatility surface \cite{DengMallettMcCann2011,FarkasFerrariUlrych2022}.
Accordingly, the model adopted in this paper must combine stochastic volatility and discontinuous price movements while allowing the positive and negative jump tails to be controlled separately.

To achieve this objective, we introduce a two-tail tempered-Pareto stochastic-volatility jump-diffusion (TTP--SVJD) framework. The tempered-Pareto specification preserves Pareto-type flexibility in the distribution of extreme jump magnitudes while imposing exponential tempering. This combination is particularly useful in a multiplicative jump-price model: it retains substantial tail flexibility for actuarial risk analysis while providing the exponential integrability required for the jump compensator and risk-neutral martingale condition. Tempered jump specifications are consistent
with the broader exponential-Lévy literature in financial modelling \cite{ContTankov2004,Tankov2004}. The positive and negative jump components are parameterized separately, allowing their frequencies and tail shapes to play distinct economic roles,
while the stochastic-volatility component captures time-varying continuous risk and leverage effects. The resulting specification is therefore designed
not only to reproduce non-Gaussian return behaviour, but also to reflect the specific contractual asymmetry embedded in Athena autocalls.

A second issue, which is essential for the present paper, concerns the probability measure under which the model is specified. Pricing and actuarial risk measurement do not play the same probabilistic role. Arbitrage-free valuation is performed under an equivalent martingale measure $\mathbb Q$, where discounted traded asset prices satisfy the martingale condition \cite{BinghamKiesel2004,ElKarouiGobet2011}, whereas historical estimation and the statistical distribution of realized outcomes are naturally interpreted under a physical probability measure $\mathbb P$. Consequently, it is not sufficient for our purposes to postulate the stochastic dynamics directly under $\mathbb Q$. A coherent framework should make explicit the relationship between the physical and pricing dynamics through an equivalent change of probability measure. In models containing both Brownian and jump components, such measure transformations modify the Brownian drifts as well as the compensator of the jump measure \cite{ContTankov2004}.

This distinction becomes particularly important because stochastic-volatility
and jump models generally lead to incomplete markets. In such models, not all sources of uncertainty can in general be perfectly replicated by a finite family of traded securities. Jump models are especially relevant in this respect because a continuously distributed jump mark introduces a continuum of possible jump amplitudes and therefore a rich set of jump-risk directions \cite{ContTankov2004}. Hence, absence of arbitrage does not necessarily identify a unique equivalent martingale measure. Instead, several pricing measures may be compatible with the martingale condition, and an additional selection principle is required. In practical option-pricing applications, the selected risk-neutral measure is therefore inferred from observed derivative prices through calibration rather than from historical dynamics alone
\cite{ContTankov2004,ContTankov2006}.

An additional structural issue concerns the support of the jump law. Because the physical and pricing measures are required to be equivalent, jump regions
that are possible under one measure cannot be ruled out under the other. When $x_+$ and $x_-$ are interpreted as the essential support thresholds of the positive and negative jump magnitudes, respectively, these boundaries are therefore preserved under an equivalent structure-preserving change of measure. This property will be formalized in the stochastic-model section.

The distinction between the physical measure $\mathbb P$ and the pricing measure $\mathbb Q$, together with the incompleteness of the stochastic-volatility jump-diffusion market, provides an additional motivation for developing the model in a fully explicit form. Historical observations provide information on the physical dynamics of volatility, jump arrivals, and tail behaviour, but they do not uniquely determine the risk-neutral dynamics required for derivative valuation. In an incomplete market,
no-arbitrage alone does not identify a unique pricing measure. The risk-neutral dynamics must therefore be further specified using additional
market information, typically through calibration to liquid derivative prices
\cite{ContTankov2004,ContTankov2006,Tankov2004}. The explicit construction of the passage from $\mathbb P$ to $\mathbb Q$ is
therefore economically substantive rather than merely technical: it identifies which characteristics of the model are preserved under an equivalent change of measure, which characteristics may incorporate risk premia, and which quantities must ultimately be inferred from market prices. Beyond its theoretical role, the proposed framework provides a coherent basis for empirical calibration and numerical analysis of Athena autocalls. By explicitly distinguishing physical from risk-neutral dynamics, it enables a systematic assessment of how tail-risk premia and changes in jump characteristics affect valuation, early-redemption behaviour, effective lifetime, and extreme capital-loss risk.

This paper makes five main contributions.

First, it provides a unified contractual and actuarial representation of
Athena autocalls by formulating the payoff as a path-dependent contingent
claim with a discrete stopping mechanism, a stochastic effective lifetime,
and a conditional capital-loss exposure. This formulation makes it possible
to analyze the product beyond its initial model value and to distinguish
between contractual maturity and realized economic lifetime. It also provides
a natural framework for defining early-redemption probabilities, effective
lifetime, the capital-loss variable, and the associated tail-risk measures.

Second, the paper develops a two-tail actuarial interpretation of the
underlying jump risk. The contractual structure suggests a first-order
distinction between the roles played by positive and negative extreme
movements. Positive jumps are directly associated with movements toward the
autocall barrier and therefore with the early-redemption and effective-lifetime
mechanism, whereas negative jumps are directly associated with movements
toward the protection barrier and therefore with capital-loss probability and
severity. This distinction should not be interpreted as a general monotonicity
statement, since both tails, the jump compensator, and the stochastic-volatility
dynamics jointly affect the path of the underlying. The resulting
capital-loss distribution can naturally be studied through tail-based risk
measures such as Value-at-Risk and Tail Value-at-Risk
\cite{ArtznerDelbaenEberHeath1999,RockafellarUryasev2000,
	McNeilFreyEmbrechts2015,Salhi2016}.

Third, the paper develops the stochastic-volatility two-tail jump-diffusion
framework jointly under the physical measure $\mathbb P$ and the pricing
measure $\mathbb Q$. Rather than postulating the risk-neutral dynamics
independently, it constructs the passage from $\mathbb P$ to $\mathbb Q$
through an explicit equivalent change of measure affecting both the Brownian
components and the compensator of the marked jump process. This formulation
clarifies the respective roles of physical and risk-neutral parameters and
identifies which structural characteristics of the model are preserved under
the change of measure. In particular, when the thresholds $x_+$ and $x_-$
are interpreted as structural support boundaries of the TTP law, their
invariance follows from equivalence of the jump measures.

Fourth, the paper examines the incompleteness generated by stochastic
volatility and continuously distributed jump marks. The unspanned
stochastic-volatility component introduces an additional continuous source of
risk, while the continuous mark distribution generates an
infinite-dimensional family of jump-risk directions. Consequently, a finite
family of traded securities cannot in general span all admissible sources of
risk, and the no-arbitrage condition does not uniquely determine the
equivalent martingale measure. The paper therefore characterizes an
admissible family of structure-preserving pricing measures, providing the
theoretical basis for distinguishing historical estimation from risk-neutral
selection and subsequent market calibration
\cite{ContTankov2004,Tankov2004}.

Fifth, the theoretical framework is complemented by a stylized Monte Carlo
analysis under both $\mathbb P$ and $\mathbb Q$. The numerical experiments
estimate the distribution of early-redemption dates, expected effective
lifetime, capital-loss probability, VaR and TVaR, together with the model
price under the risk-neutral measure. Sensitivity analyses with respect to
the positive-tail parameters $(\alpha_+,\beta_+)$ and the negative-tail
parameters $(\alpha_-,\beta_-)$ illustrate how the two tails affect the
contractual risk mechanisms. In particular, the simulations show that the
effect of positive-tail heaviness on early redemption may differ between
$\mathbb P$ and $\mathbb Q$, whereas, over the stylized parameter ranges
considered, heavier negative tails are associated with higher capital-loss
probabilities and larger tail losses. These experiments are illustrative
rather than calibrated and are intended to quantify the mechanisms developed
theoretically in the paper.

The remainder of the paper is organized as follows.
Section~\ref{sec:contract} formalizes the contractual structure of the Athena
autocall and introduces the early-redemption mechanism, the effective
lifetime, the capital-loss variable, and the associated tail-risk measures.
Section~\ref{sec:TTP-framework} develops the TTP--SVJD framework under the
physical and risk-neutral measures, analyzes market incompleteness, constructs
the admissible family of equivalent martingale measures, and establishes the
conditions ensuring the admissibility of the structure-preserving change of
measure.
Section~\ref{sec:interpretation} discusses the financial interpretation of
the model parameters and the suitability of the TTP--SVJD framework for
Athena autocalls, and provides a stylized Monte Carlo illustration of pricing,
early-redemption, effective-lifetime, and capital-loss mechanisms under
$\mathbb P$ and $\mathbb Q$, together with sensitivity analyses for the two
jump tails.
Finally, Section~\ref{sec:conclusion} concludes the paper and discusses the
perspective of historical estimation and market-based calibration.

\section{Athena Autocall: Stochastic setting, contractual structure and actuarial risk}
\label{sec:contract}
This section introduces the contractual and probabilistic setting of the Athena
autocall before specifying the stochastic dynamics of the underlying. We first define the information structure and the underlying process, then formalize the early-redemption mechanism, payoff, effective lifetime, and capital-loss exposure. This pathwise formulation separates the contractual architecture of the product from the particular probability measure subsequently used for pricing under $\mathbb Q$ or actuarial assessment under $\mathbb P$.

\subsection{Stochastic setting and underlying process}
Fix a finite time horizon $T>0$. We consider a filtered measurable space
$
(\Omega,\mathcal F,\mathbf F=(\mathcal F_t)_{0\leq t\leq T}),
$
where $\mathbf F$ represents the flow of information available over time.

The underlying asset is represented by a strictly positive,
$\mathbf F$-adapted c\`adl\`ag process
$
S=(S_t)_{0\leq t\leq T}.
$

At this stage, no particular stochastic dynamics or probability measure are
imposed on $S$. The purpose is first to define the contractual structure of
the Athena autocall independently of a specific model for the underlying.

The filtration $\mathbf F$ is assumed to contain all information relevant to
the evolution of the underlying and, later, to the stochastic-volatility and
jump components of the model. The precise stochastic basis, including the
Brownian drivers, the marked jump process, and the physical probability
measure $\mathbb P$, will be specified in Section \ref{sec:TTP-framework}.

This separation is useful because the contractual events introduced below
are pathwise objects. In particular, the early-redemption events are defined
independently of the probability measure subsequently used to evaluate them.
Throughout the paper, $\mathbb P$ denotes the physical, or historical,
probability measure describing the real-world dynamics of the underlying,
whereas $\mathbb Q$ denotes an equivalent martingale measure used for
arbitrage-free pricing.

Accordingly, the same contractual event may be considered under either
measure, but with a different interpretation. For example,
$\mathbb P(\tau\leq T)$ represents a real-world early-redemption probability,
whereas $\mathbb Q(\tau\leq T)$ is the corresponding risk-neutral probability
relevant for valuation.

\subsection{Structured products and Athena autocalls}

A structured product is a pre-packaged financial instrument designed to deliver a specified risk-return profile by combining standard financial assets with derivative components. In practice, equity-linked structured notes are often built from a debt component and embedded options, so that the final payoff depends on the performance of an underlying equity, equity index, basket, fund, commodity, rate, or credit reference. This distinguishes a structured note from a standard derivative traded on its own. A vanilla option gives a direct optional payoff; a forward or a future gives a linear exposure to the underlying; a standard bond pays contractual coupons and principal according to a fixed schedule. By contrast, a structured product embeds derivatives inside an investment wrapper and transforms a market view into a contractual payoff profile \cite{ChanGuoLeeLi2024}.

An Athena autocall is a particular equity-linked autocallable structured note. Its defining feature is the presence of a finite set of observation dates at which the product may be automatically redeemed if the underlying is above a contractual autocall level. If the autocall condition is satisfied, the product terminates before final maturity and the investor receives a predefined redemption amount, usually including an accumulated gain. If the autocall condition is never satisfied, the investor remains exposed until final maturity, where the payoff depends on the final level of the underlying and on the protection barrier. This makes the product both path-dependent and horizon-dependent: the payoff depends not only on the terminal value of the underlying, but also on whether the underlying crossed the autocall level on one of the observation dates.

From a financial point of view, Athena autocalls are attractive because they offer conditional yield enhancement in markets where investors may expect moderate positive performance or range-bound dynamics. From a mathematical and actuarial point of view, they are interesting because they combine three dimensions that must be analyzed jointly:
\[
\text{conditional yield},
\qquad
\text{random effective lifetime},
\qquad
\text{conditional capital-loss risk}.
\]
The purpose of this section is to formalize these contractual mechanisms before introducing the stochastic model in the next section.

\subsection{Contractual notation}

Consider an Athena autocall written on the underlying process
$S=(S_t)_{0\leq t\leq T}$ introduced above. Let $S_0>0$ denote the
initial reference level of the underlying. The contract has a notional amount
$N>0$, a final maturity date $T$, and a finite sequence of observation dates
$
0<t_1<t_2<\cdots<t_K<T.
$
At each observation date $t_k$, the product is tested against an autocall barrier
$
H_A=B_A S_0,
$
where $B_A>0$ is expressed as a percentage of the initial level. The final protection barrier is
$
H_P=B_P S_0,$ $0<B_P<1,$ where $B_P$ is also expressed as a percentage of the initial level. The accumulated contractual gain paid upon redemption at date $t_k$ is denoted by $C_k$. In a simple annualized specification, one may take
$
C_k = c\,t_k,
$
where $c$ is the contractual annual gain rate. More generally, the sequence $(C_k)_{k=1}^K$ is specified directly in the final terms of the product. The gain paid at maturity in the favourable final scenario is denoted by $C_T$ (with $C_T=c\,T$ in the annualized specification). We assume throughout that $B_P<B_A$, so that $H_P<H_A$ and the three cases of the maturity payoff below are well defined.

The main contractual quantities are summarized in Table~\ref{tab:contractual-notation}.

\begin{table}[htbp]
	\centering
	\small
	\caption{Main contractual notation for an Athena autocall.}
	\label{tab:contractual-notation}
	\begin{tabular}{lll}
		\toprule
		Symbol & Meaning & Interpretation \\
		\midrule
		$N$ & Notional amount & Reference capital of the note \\
		$S_0$ & Initial underlying level & Contractual reference level \\
		$T$ & Final maturity & Maximum contractual lifetime \\
		$t_1,\ldots,t_K$ & Observation dates & Dates on which autocall may occur \\
		$B_A$ & Autocall level & Early redemption threshold as percentage of $S_0$ \\
		$H_A=B_A S_0$ & Autocall barrier & Absolute early redemption level \\
		$B_P$ & Protection level & Final capital protection threshold as percentage of $S_0$ \\
		$H_P=B_P S_0$ & Protection barrier & Absolute protection barrier at maturity \\
		$C_k$ & Accumulated gain & Contractual gain paid if called at $t_k$ \\
		{$C_T$} & {Final gain} & {Contractual gain paid at maturity if $S_T\geq H_A$} \\
		\bottomrule
	\end{tabular}
\end{table}

This notation is intentionally generic. In an empirical implementation, the
observation dates, payment dates, day-count conventions, autocall level,
protection barrier, decrement-index rules, issuer credit features, and
settlement conventions would be specified directly from the legal
documentation of the product.

\subsection{Early redemption as a discrete stopping time}

The early-redemption mechanism can be formalized through a discrete stopping time. Define
\[
\tau = \inf\{t_k:\; S_{t_k}\geq H_A,\; k=1,\ldots,K\},
\]
with the convention that $\tau=\infty$ if the autocall condition is never satisfied before maturity. Since $\{\tau=t_k\}\in\mathcal F_{t_k}$ for every $k$, $\tau$ is an $\mathbf F$-stopping time with values in $\{t_1,\ldots,t_K,\infty\}$; moreover, because $t_K<T$, the events $\{\tau<\infty\}$ and $\{\tau\leq T\}$ coincide. Equivalently,
\[
\{\tau=t_k\}
=
\{S_{t_1}<H_A,\ldots,S_{t_{k-1}}<H_A,\;S_{t_k}\geq H_A\}.
\]
This representation is important because the autocall feature is not a continuous barrier monitored at every instant. It is a discrete contractual test performed only at predetermined observation dates. Therefore, the relevant question is not only whether the underlying can move above the autocall level, but whether it is above that level exactly on one of the observation dates.

The probability of early redemption at date $t_k$ under the pricing measure $\mathbb Q$ is
\[
q_k^{\mathrm{call}}
=
\mathbb Q(\tau=t_k),
\qquad k=1,\ldots,K.
\]
The total probability of early redemption before maturity is
\[
q^{\mathrm{call}}
=
\mathbb Q(\tau<\infty)
=
\sum_{k=1}^{K}\mathbb Q(\tau=t_k).
\]
These probabilities are central in the economic interpretation of the contract because they determine the likelihood that the investor receives the accumulated gain early and exits the product before the final maturity.

\subsection{Discounted payoff representation}

Let $D(0,t)$ denote the discount factor from date $t$ to date $0$. If the product is redeemed early at $t_k$, the undiscounted payoff is written as
\[
\Pi_{t_k}^{\mathrm{call}}=N(1+C_k).
\]
If the product is not redeemed early, the final payoff at maturity is written in the simplified Athena form
\[
\Pi_T^{\mathrm{mat}}
=
\begin{cases}
	N(1+C_T), & S_T\geq H_A,\\[1mm]
	N, & H_P\leq S_T < H_A,\\[1mm]
	N\,S_T/S_0, & S_T < H_P.
\end{cases}
\]
This final payoff can be adapted to the exact legal terms of the product. The first case corresponds to a favourable final scenario. The second case corresponds to capital protection without gain. The third case corresponds to the loss scenario in which the protection barrier is breached and the investor becomes exposed to the downside performance of the underlying.

The discounted payoff of the note can therefore be written as
\[
X
=
\sum_{k=1}^{K}D(0,t_k)\,N(1+C_k)\,\mathbf 1_{\{\tau=t_k\}}
+
D(0,T)\,\Pi_T^{\mathrm{mat}}\,\mathbf 1_{\{\tau=\infty\}}.
\]
Under an arbitrage-free pricing framework, the model price is then
$
P_0=\mathbb E^{\mathbb Q}[X].
$ When the discount factors are deterministic, $D(0,t)=\exp\big(-\int_0^t r_s\,ds\big)$, the price decomposes as
\begin{equation*}
	\begin{aligned}
		P_0
		={}& N\sum_{k=1}^{K}D(0,t_k)(1+C_k)\,\mathbb Q(\tau=t_k)
		+N\,D(0,T)\Big[(1+C_T)\,\mathbb Q(\tau=\infty,\,S_T\geq H_A)
		+\mathbb Q(\tau=\infty,\,H_P\leq S_T<H_A)\Big]\\
		&\qquad+N\,D(0,T)\,\mathbb E^{\mathbb Q}\Big[\frac{S_T}{S_0}\,\mathbf 1_{\{\tau=\infty,\,S_T<H_P\}}\Big],
	\end{aligned}
	\label{eq:price-decomposition}
\end{equation*}
so that $P_0$ depends on the model only through the joint $\mathbb Q$-law of $(S_{t_1},\ldots,S_{t_K},S_T)$.

This formula is compact, but it contains the main difficulty of the product: the expectation involves a path-dependent stopping event, a final barrier mechanism, discounting, and the risk-neutral distribution of the underlying at several future dates.

\subsection{Effective lifetime and exposure horizon}

The contractual maturity of the note is fixed at $T$, but the realized economic lifetime is random. Define the effective lifetime by
\[
\widetilde T
=
\begin{cases}
	\tau, & \tau<\infty,\\
	T, & \tau=\infty.
\end{cases}
\]
Its expectation under the pricing measure is
\[
\mathbb E^{\mathbb Q}[\widetilde T]
=
\sum_{k=1}^{K}t_k\,\mathbb Q(\tau=t_k)
+T\,\mathbb Q(\tau=\infty).
\]
The distribution of $\widetilde T$ is a key output of the model. It indicates whether the product behaves mainly as a short-horizon investment, due to frequent early redemption, or as a long-horizon exposure, due to the persistence of the note until maturity. This is why autocallables should not be analyzed only through their final maturity. Their risk and return profile depends on the random exposure horizon induced by the stopping mechanism.

This notion has an actuarial interpretation. In insurance and actuarial risk analysis, the timing of future cash flows is often as important as their amount. For an Athena autocall, the investor's exposure horizon, reinvestment timing and capital-at-risk period are all governed by $\widetilde T$. A product with a high initial model price may still generate a short effective lifetime, while a product with a low probability of early redemption may expose the investor to downside risk over the full contractual horizon.

\subsection{Capital-loss variable and tail-risk measures}
\label{Capital-loss.sec}
For the purpose of actuarial risk analysis, we define the undiscounted redemption amount received by the investor as
\[
\Pi
=
\sum_{k=1}^{K}N(1+C_k)\mathbf 1_{\{\tau=t_k\}}
+
\Pi_T^{\mathrm{mat}}\mathbf 1_{\{\tau=\infty\}}.
\]
The capital-loss variable is then
\[
L=(N-\Pi)^+.
\]
In this convention, $L=0$ when the investor receives at least the notional amount. A strictly positive loss occurs only when no early redemption takes place and the final protection barrier is breached. Under the simplified payoff above,
\[
L
=
N\left(1-\frac{S_T}{S_0}\right)^+
\mathbf 1_{\{\tau=\infty,\,S_T<H_P\}}.
\]
This expression shows explicitly that the capital-loss risk is driven by a joint event: absence of early redemption and severe final downside movement.

The loss distribution has a simple structure, which holds under any probability measure and for any model of the underlying. For $\mathbb M\in\{\mathbb P,\mathbb Q\}$, write $\mathrm{VaR}^{\mathbb M}_\alpha$ and $\mathrm{TVaR}^{\mathbb M}_\alpha$ for the risk measures defined below, computed under $\mathbb M$.

\begin{proposition}[Structure of the capital-loss distribution]\label{prop:loss-structure}
	Let $\mathbb M\in\{\mathbb P,\mathbb Q\}$ and set $\pi_L^{\mathbb M}=\mathbb M(\tau=\infty,\,S_T<H_P)$. Then:
	\begin{enumerate}
		\item $\mathbb M(L=0)=1-\pi_L^{\mathbb M}$ and $L\in\{0\}\cup\big(N(1-B_P),\,N\big)$ $\mathbb M$-almost surely. Thus the law of $L$ has an atom at zero and does not charge the interval $(0,N(1-B_P)]$.
		\item $\mathrm{VaR}^{\mathbb M}_\alpha(L)=0$ if $\alpha\leq 1-\pi_L^{\mathbb M}$, and $\mathrm{VaR}^{\mathbb M}_\alpha(L)\geq N(1-B_P)$ if $\alpha> 1-\pi_L^{\mathbb M}$.
		\item If $\alpha\leq 1-\pi_L^{\mathbb M}$, then
		\[
		\mathrm{TVaR}^{\mathbb M}_\alpha(L)
		=\frac{\mathbb E^{\mathbb M}[L]}{1-\alpha}
		=\frac{N}{1-\alpha}\,
		\mathbb E^{\mathbb M}\Big[\Big(1-\frac{S_T}{S_0}\Big)\mathbf 1_{\{\tau=\infty,\,S_T<H_P\}}\Big].
		\]
	\end{enumerate}
\end{proposition}

\begin{proof}
	(1) On $\{\tau=\infty,\,S_T<H_P\}$ we have $0<S_T/S_0<B_P<1$, hence $N(1-B_P)<L<N$; on the complement, $L=0$. (2) By (1), $\mathbb M(L\leq \ell)=1-\pi_L^{\mathbb M}$ for every $\ell\in[0,N(1-B_P)]$, and the claim follows from the definition of the quantile. (3) Since $\int_0^1\mathrm{VaR}^{\mathbb M}_u(L)\,du=\mathbb E^{\mathbb M}[L]$ and $\mathrm{VaR}^{\mathbb M}_u(L)=0$ for $u\leq 1-\pi_L^{\mathbb M}$, we get $\int_\alpha^1\mathrm{VaR}^{\mathbb M}_u(L)\,du=\mathbb E^{\mathbb M}[L]$ whenever $\alpha\leq 1-\pi_L^{\mathbb M}$.
\end{proof}

Proposition~\ref{prop:loss-structure} shows that the Value-at-Risk of the note is uninformative below the level $1-\pi_L^{\mathbb M}$ and jumps directly to at least $N(1-B_P)$ above it; the two quantities that must be computed from the model are therefore the loss probability $\pi_L^{\mathbb M}$ and the conditional law of $S_T$ on the loss event.

For $\mathbb M\in\{\Pp,\Qq\}$ and a confidential level $\alpha\in(0,1)$, define
\[
\operatorname{VaR}^{\mathbb M}_\alpha(L)
=
\inf\left\{
\ell\in\mathbb R:
\mathbb M(L\leq\ell)\geq\alpha
\right\},
\]
and
\[
\operatorname{TVaR}^{\mathbb M}_\alpha(L)
=
\frac{1}{1-\alpha}
\int_\alpha^1
\operatorname{VaR}^{\mathbb M}_u(L)\,du.
\]

These quantities provide a complementary view to the model price. When
$\mathbb M=\Pp$, they describe the real-world capital-loss distribution and
therefore have their natural actuarial interpretation. When
$\mathbb M=\Qq$, they summarize the same contractual loss under risk-neutral
dynamics and should be interpreted as pricing-related quantities rather than
forecasts of realized investor losses. This distinction is consistent with
the actuarial loss-modelling perspective, where model specification,
calibration, validation, and tail-risk measurement are treated as connected
components of the analysis \cite{KlugmanPanjerWillmot2019}.

\subsection{Two-tail actuarial interpretation}

The contractual structure suggests a useful first-order distinction between
the two jump tails. Positive jumps are directly associated with upward
movements toward the autocall level and therefore affect the early-redemption
mechanism and the distribution of the effective lifetime. Negative jumps,
by contrast, are directly associated with downward movements toward the
protection barrier and therefore affect the probability and severity of
capital loss.

This interpretation should not be understood as a general monotonicity
statement. For a fixed expected total return under $\Pp$, or a fixed
risk-neutral drift under $\Qq$, a change in the positive jump distribution
also changes the jump compensator through $\kappa_Z$, and hence modifies the
continuous drift between jumps. Moreover, negative jumps may delay early
redemption, while the terminal loss event
$
\{\tau=\infty,\;S_T<H_P\}
$
depends on the entire path of the underlying and therefore on both tails.
The positive-tail/negative-tail distinction is consequently a contractual
and first-order economic interpretation whose quantitative magnitude must
be assessed within the full model.

The contractual asymmetry may therefore be summarized as
\[
\boxed{
	\text{positive tail}
	\longrightarrow
	\text{early-redemption and lifetime mechanism},
}
\]
whereas
\[
\boxed{
	\text{negative tail}
	\longrightarrow
	\text{protection-barrier and capital-loss mechanism}.
}
\]

This first-order interpretation motivates the separate parametrization of
positive and negative jump tails in the TTP--SVJD framework developed in the
next section.

\section{Physical and risk-neutral TTP--SVJD framework}
\label{sec:TTP-framework}
This section places the two-tail tempered-Pareto stochastic-volatility jump-diffusion (TTP--SVJD) model on an explicit stochastic and measure-theoretic foundation. The model is first specified under the physical probability measure $\mathbb P$. We then examine the sources of market incompleteness and the resulting non-uniqueness of equivalent martingale
measures. A family of equivalent measures is subsequently constructed through a Girsanov transformation acting jointly on the Brownian and marked-jump components. After imposing the stock martingale condition and preserving the stochastic-volatility and TTP structures, we characterize the admissible risk-neutral dynamics under $\mathbb Q$ and discuss a calibration-compatible selection of the pricing measure.

This construction is consistent with the treatment of incomplete jump-diffusion and stochastic-volatility markets in \cite{Bates1996,Runggaldier2003}. For comparison, we also discuss the alternative route of approximate market completion, following the finite-factor approximation approach initiated by Jensen \cite{Jensen1999} and further developed in related work \cite{Leon2002,He2006,Mina2015}.

\subsection{Stochastic basis under the physical measure}

Fix a finite horizon $T>0$. We work on a filtered probability space
$
(\Omega,\mathcal F,\mathbf F=(\mathcal F_t)_{0\leq t\leq T},\mathbb P),
$
satisfying the usual conditions of completeness and right-continuity. Since
the analysis is restricted to the finite horizon $[0,T]$, we set
$
\mathcal F=\mathcal F_T,
$
so that $\mathcal F_T$ contains all information generated by the model up to
the contractual maturity.

Let
$
B^{1,\mathbb P}
=
(B_t^{1,\mathbb P})_{0\leq t\leq T}$ and $
B^{2,\mathbb P}
=
(B_t^{2,\mathbb P})_{0\leq t\leq T}
$
be two independent standard Brownian motions under $\mathbb P$.

The discontinuous component is described by an integer-valued Poisson
random measure
$
\mu(dt,dz)
$
on $[0,T]\times E$, independent of the Brownian vector under
$\mathbb P$, where the jump-mark space is
$
E
=
(-\infty,-x_-]\cup[x_+,\infty)$, $
x_+>0, x_->0.
$
The compensator of $\mu$ under $\mathbb P$ is assumed to be
$
\nu^{\mathbb P}(dz)\,dt
=
\lambda^{\mathbb P}
F_Z^{\mathbb P}(dz)\,dt,
$
with
$
0<\lambda^{\mathbb P}<\infty.
$

Hence the jump component has finite activity. The compensated random
measure is
\[
\widetilde\mu^{\mathbb P}(dt,dz)
=
\mu(dt,dz)-\nu^{\mathbb P}(dz)\,dt.
\]

Equivalently, if
$
N^\mu_t=\mu((0,t]\times E),
$
then $N$ is a Poisson process with intensity $\lambda^{\mathbb P}$ and
$$
J_t
=
\int_0^t\int_E z\,\mu(ds,dz)
=
\sum_{j=1}^{N_t} Z_j
$$
is a compound Poisson process.

The filtration $\mathbf F$ is taken to be the usual augmentation (in the sense of \cite[IV-48]{Dellacherie1975}) of the
filtration generated by the two Brownian motions and the marked jump
process:
\[
\mathcal F_t
=
\sigma\!\left(
B_s^{1,\mathbb P},
B_s^{2,\mathbb P},
\mu((0,s]\times A):
0\leq s\leq t,\;
A\in\mathcal B(E)
\right)^{\mathrm{aug}}.
\]

Thus, at each time $t$, the information set contains the continuous
return shocks, the volatility shocks, and all jump times and jump marks
observed up to time $t$.

\subsection{Continuous risk factors}

To recover the spot--variance correlation used in the TTP--SVJD model, define
$
W_t^{S,\mathbb P}
=
B_t^{1,\mathbb P},
$
and
$
W_t^{V,\mathbb P}
=
\rho B_t^{1,\mathbb P}
+
\sqrt{1-\rho^2}\,
B_t^{2,\mathbb P},
\
\rho\in{(-1,1)}.
$ Then
$
d\langle W^{S,\mathbb P},
W^{V,\mathbb P}\rangle_t
=
\rho\,dt.
$ The process $W^{S,\mathbb P}$ drives the continuous component of the
underlying return, whereas $W^{V,\mathbb P}$ drives the stochastic
variance. When $|\rho|<1$, the model contains two genuinely distinct
Brownian risk directions. The boundary cases $\rho=\pm1$ reduce the
continuous risk dimension to one. These degenerate cases are excluded throughout, because the volatility-risk-premium equation \eqref{eq:volprem} can be solved for $\eta^2$ only when $|\rho|<1$.

\subsection{TTP--SVJD dynamics under the physical measure}

Let the money-market account satisfy
$
dS^0_t=r_tS^0_t\,dt,$ $
S^0_0=1,
$
where $r_t$ is assumed deterministic, or more generally predictable and
integrable. Let $q_t$ denote the dividend yield or the equivalent carry or
index-decrement adjustment.

Under the physical measure $\mathbb P$, the underlying and its stochastic
variance are specified by
\begin{align}
	\frac{dS_t}{S_{t-}}
	={}&
	\left(
	b_t^{\mathbb P}
	-q_t
	-\lambda^{\mathbb P}\kappa_Z^{\mathbb P}
	\right)dt
	+
	\sqrt{V_t}\,dW_t^{S,\mathbb P}
	+
	\int_E(e^z-1)\mu(dt,dz),
	\label{eq:P-stock}
\end{align}
and
\begin{equation}
	dV_t
	=
	\kappa_V^{\mathbb P}
	\left(
	\theta_V^{\mathbb P}-V_t
	\right)dt
	+
	\xi_V\sqrt{V_t}\,
	dW_t^{V,\mathbb P},
	\qquad V_0>0,
	\label{eq:P-variance}
\end{equation}
where $\kappa_V^{\mathbb P}>0$, $\theta_V^{\mathbb P}>0$ and $\xi_V>0$. We assume the Feller condition $2\kappa_V^{\mathbb P}\theta_V^{\mathbb P}\geq\xi_V^2$, so that $V_t>0$ for all $t\in[0,T]$, $\mathbb P$-almost surely.
Here
\[
\kappa_Z^{\mathbb P}
=
\mathbb E^{\mathbb P}[e^Z-1]
=
\int_E(e^z-1)F_Z^{\mathbb P}(dz).
\]

The quantity $b_t^{\mathbb P}$ represents the physical expected total
return before the dividend or carry adjustment. The term
$
-\lambda^{\mathbb P}\kappa_Z^{\mathbb P}
$
compensates for the predictable mean of the raw compound-Poisson jump
component.

Equivalently, using the compensated jump measure,
\begin{equation}
	\frac{dS_t}{S_{t-}}
	=
	(b_t^{\mathbb P}-q_t)dt
	+
	\sqrt{V_t}\,dW_t^{S,\mathbb P}
	+
	\int_E(e^z-1)
	\widetilde\mu^{\mathbb P}(dt,dz).
	\label{eq:P-stock-compensated}
\end{equation}

\subsection{Physical two-tail tempered-Pareto jump law}

Under the physical measure, the logarithmic jump size $Z$ is assumed to
follow a two-tail tempered-Pareto distribution. Its density is written as
\begin{align}
	f_Z^{\mathbb P}(z)
	={}&
	p^{\mathbb P}
	C_+^{\mathbb P}
	z^{-(\alpha_+^{\mathbb P}+1)}
	e^{-\beta_+^{\mathbb P}z}
	\mathbf 1_{\{z\geq x_+\}}
	+
	(1-p^{\mathbb P})
	C_-^{\mathbb P}
	|z|^{-(\alpha_-^{\mathbb P}+1)}
	e^{-\beta_-^{\mathbb P}|z|}
	\mathbf 1_{\{z\leq -x_-\}}.
	\label{eq:P-TTP}
\end{align}

The parameters $p^{\mathbb P}$ and $1-p^{\mathbb P}$ determine the
relative frequencies of positive and negative jumps. The parameters
$\alpha_\pm^{\mathbb P}$ control the Pareto-type tail shape, whereas
$\beta_\pm^{\mathbb P}$ determine the exponential tempering. We assume $p^{\mathbb P}\in(0,1)$, so that both tails are charged. The thresholds must be strictly positive: since $z\mapsto|z|^{-(\alpha+1)}$ is not integrable at the origin, the condition $x_\pm>0$ is precisely what makes the jump component of finite activity.

The quantities $x_+>0$ and $x_->0$ are the lower support thresholds of
the positive and negative jump magnitudes, respectively. Their role will
be important when the equivalent change of measure is introduced below.

We assume sufficient integrability for the stock dynamics, in particular
$
\int_E
|e^z-1|
\,\nu^{\mathbb P}(dz)
<\infty.
$

\subsubsection{Two-tail tempered-Pareto jump law}

Under the physical measure $\mathbb P$, the jump mark $Z$ follows a
two-component mixture. In particular,
\[
\mathbb P(Z>0)=p^{\mathbb P},
\qquad
\mathbb P(Z<0)=1-p^{\mathbb P},
\]
and we may write
\begin{equation}
	Z=
	\begin{cases}
		X_+, & \text{with probability }p^{\mathbb P},\\
		-X_-, & \text{with probability }1-p^{\mathbb P},
	\end{cases}
	\label{eq:Z-mixture}
\end{equation}
where $X_+>0$ and $X_->0$ denote respectively the magnitudes of positive
and negative jumps under $\mathbb P$. From \eqref{eq:P-TTP}, the conditional jump-magnitude distributions under $\mathbb P$ are tempered-Pareto:
\begin{align*}
	f_+(x)
	&=C^{\mathbb P}_+x^{-(\alpha^{\mathbb P}_++1)}e^{-\beta^{\mathbb P}_+x}\mathbf 1_{\{x\geq x_+\}},\\
	f_-(x)
	&=C^{\mathbb P}_-x^{-(\alpha^{\mathbb P}_-+1)}e^{-\beta^{\mathbb P}_-x}\mathbf 1_{\{x\geq x_-\}},
\end{align*}
with $
\alpha^{\mathbb P}_+>0$, $\alpha^{\mathbb P}_->0$, $\beta^{\mathbb P}_+>0$, $\beta^{\mathbb P}_->0$, $x_+>0$, and $x_->0$. The constants $C^{\mathbb P}_+$ and $C^{\mathbb P}_-$ normalize the densities. Since
\[
\int_x^\infty u^{-\alpha-1}e^{-\beta u}\,du
=
\beta^\alpha\Gamma(-\alpha,\beta x){,}
\]
where {$\Gamma(a,x)=\int_x^\infty t^{a-1}e^{-t}\,dt$ is the upper incomplete gamma function, which is well defined for every real $a$ when $x>0$,} one obtains
\[
C^{\mathbb P}_+
=
\frac{1}{
	(\beta^{\mathbb P}_+)^{\alpha^{\mathbb P}_+}
	\Gamma(-\alpha^{\mathbb P}_+,\beta^{\mathbb P}_+x_+)
},
\quad
C^{\mathbb P}_-
=
\frac{1}{
	(\beta^{\mathbb P}_-)^{\alpha^{\mathbb P}_-}
	\Gamma(-\alpha^{\mathbb P}_-,\beta^{\mathbb P}_-x_-)
}.
\]

\subsubsection{Why exponential tempering is required}
The use of exponential tempering is motivated by the multiplicative nature of
the jump component. Since a logarithmic jump $Z$ changes the underlying price
according to $S_t=S_{t-}e^Z$, the stock dynamics require suitable exponential moments of the jump
distribution.

This requirement is particularly important for the positive tail. A pure
Pareto specification,
\[
f_+(x)\propto x^{-(\alpha_+^{\mathbb P}+1)},
\quad x\geq x_+,
\]
is heavy-tailed, but it satisfies
\[
\mathbb E^{\mathbb P}[e^{X_+}]
=
\int_{x_+}^{\infty}e^x f_+(x)\,dx
=
+\infty.
\]
Consequently, a pure Pareto positive-jump law is not suitable for the
multiplicative jump specification adopted here, since the jump correction
\[
\kappa_Z^{\mathbb P}
=
\mathbb E^{\mathbb P}[e^Z-1]
\]
would fail to be finite.

The tempered-Pareto specification resolves this difficulty by combining a
Pareto-type component with exponential damping:
\[
f_+(x)
\propto
x^{-(\alpha_+^{\mathbb P}+1)}
e^{-\beta_+^{\mathbb P}x}.
\]
Hence,
\[
e^x f_+(x)
\propto
x^{-(\alpha_+^{\mathbb P}+1)}
e^{-(\beta_+^{\mathbb P}-1)x}.
\]
The exponential tempering therefore preserves flexible heavy-tail behaviour
while restoring the exponential integrability needed for the jump
compensator and, subsequently, for the risk-neutral pricing construction
\cite{ContTankov2004}.

{It should be stressed that the tempered-Pareto law is \emph{semi-heavy-tailed}. Its density behaves like the power law $x^{-(\alpha_+^{\mathbb P}+1)}$ only on the intermediate range $x_+\leq x\lesssim 1/\beta_+^{\mathbb P}$ and decays exponentially beyond it. Consequently all moments of $X_\pm$ are finite and the jump-size law is not regularly varying. The gain in flexibility with respect to the double-exponential law of \cite{Kou2002} therefore concerns the shape of the density at moderate jump sizes, and not the asymptotic order of the tail.}

In particular, the condition $\beta_+^{\mathbb P}>1$ provides a convenient strict sufficient condition ensuring that the relevant exponential moment is finite. The corresponding risk-neutral integrability conditions and explicit exponential moments will be derived below under
$\mathbb Q$, where they enter directly into the martingale condition and the
pricing dynamics.

\subsection{Market incompleteness}

The TTP--SVJD specification introduces sources of risk that cannot, in general, be fully spanned by trading only in the money-market account and the
underlying asset. Before constructing the family of equivalent martingale measures, it is therefore important to identify precisely why the market is
incomplete. Two distinct mechanisms are involved: an unspanned stochastic-volatility risk and a continuously distributed jump-mark risk.

\subsubsection{Structural sources of incompleteness}

Consider the market generated by the money-market account and the underlying
stock following \eqref{eq:P-stock}, equivalently
\eqref{eq:P-stock-compensated}. This market is incomplete for two distinct
reasons:
\begin{enumerate}
	\item when $|\rho|<1$, the stochastic-volatility dynamics
	\eqref{eq:P-variance} generate a second Brownian risk direction that is
	not directly spanned by trading in the underlying stock;
	
	\item the jump mark has a continuous distribution under
	\eqref{eq:P-TTP}, so the associated jump-risk space is
	infinite-dimensional and cannot be spanned by the single jump exposure
	of the underlying.
\end{enumerate}

On every finite horizon $[0,T]$,
$
N^\mu_T<\infty$  $
\mathbb P\text{-a.s.},
$
because $N^\mu$ is a Poisson process. Hence, along any realized trajectory, only
finitely many jumps occur. This finite-activity property should not, however,
be confused with finite-dimensional jump risk. Before a jump occurs, its mark
may take any value in the continuum
\[
E=(-\infty,-x_-]\cup[x_+,\infty).
\]
A hedging strategy must therefore account for all admissible values of the
next jump mark, rather than only for the finitely many jump sizes eventually
observed along one ex-post path.

This distinction is well documented in the market-completion literature. Runggaldier \cite{Runggaldier2003} shows that finite-mark jump models may be completed by adding finitely many suitably chosen securities, whereas an infinite mark space generally prevents exact completion with a finite family of traded assets. Mina et al. \cite{Mina2015} similarly emphasize that a
continuously distributed jump amplitude leads to an infinite-dimensional jump-risk component and therefore motivate an approximate completion obtained
by discretizing the mark distribution, following the basic finite-mark idea of Jensen \cite{Jensen1999}. Related finite-jump approximations are developed by Le\'on et al. \cite{Leon2002}, while He et al. \cite{He2006} show that traded options can reduce jump-risk exposure without, in general, eliminating
it exactly when jump sizes are continuously distributed.

The preceding argument provides the structural intuition for market incompleteness. The same conclusion can be stated more formally by comparing
the martingale representation generated by the underlying filtration with the risk directions that can actually be generated by traded securities.

\subsubsection{A martingale-representation argument}

Market completeness is closely related to martingale representation, but an important distinction must be maintained. The predictable representation
property of the underlying sources of randomness does not by itself imply market completeness; completeness requires that the corresponding martingale integrands be attainable through self-financing strategies in the traded assets.\footnote{The equivalent martingale measures used in this subsection are constructed in Section~\ref{sec:EMM} below; only their existence is needed here.}

Under an equivalent martingale measure $\mathbb Q$ associated with the
filtration $\mathbf F$ generated by the two Brownian motions and the marked
Poisson random measure, every square-integrable contingent claim
$H\in L^2(\mathcal F_T,\mathbb Q)$ admits a representation of the form
\begin{equation}
	H
	=\E^{\Qq}[H]
	+\int_0^T \phi_t^{(1)}\,\dd B_t^{1,\Qq}
	+\int_0^T \phi_t^{(2)}\,\dd B_t^{2,\Qq}
	+\int_0^T\int_E \chi_t(z)\,\tmuQ(\dd t,\dd z).
	\label{eq:MRP}
\end{equation}
The jump integrand $\chi_t(\cdot)$ is an element of an infinite-dimensional space such as $\mathbb{L}^2(E,\nuQ)$; the space of {$\mathcal B(E)$}-measurable functions $\psi : E \rightarrow \mathbb{R}$ such that $\int_E |\psi(z)|^2\nuQ(dz)<\infty$. {Indeed, the predictable representation property holds under $\Pp$ with respect to $(B^{1,\Pp},B^{2,\Pp},\tmuP)$, because $\mathbf F$ is generated by the Brownian motions and the Poisson random measure, and it is preserved under an equivalent change of measure, the representing martingales becoming $(B^{1,\Qq},B^{2,\Qq},\tmuQ)$; see \cite[Chapter~III]{JacodShiryaev2003} and \cite{Runggaldier2003}.}

By contrast, {using the $\Qq$-dynamics \eqref{eq:finalS} derived below and the integration-by-parts formula}, the martingale part of the discounted dividend-adjusted stock $\widetilde S$ has only the exposure
\begin{equation*}
	\frac{\dd \widetilde S_t}{\widetilde S_{t-}}
	=
	\sqrt{V_t}\,\dd B_t^{1,\Qq}
	+\int_E(e^z-1)\tmuQ(\dd t,\dd z),
	\label{eq:discountedS}
\end{equation*}
where
\[
\widetilde S_t
=\exp\left\{-\int_0^t(r_s-q_s)\dd s\right\}S_t,\quad 0 \leq t \leq T.
\]
A trading strategy in the underlying stock can generate only a Brownian
integrand proportional to $\sqrt{V_t}$ in the first Brownian direction and a
jump integrand proportional to the single function
$
z\longmapsto e^z-1.
$
It cannot generate an arbitrary exposure to the second Brownian direction
$B^{2,\Qq}$, nor can it reproduce an arbitrary jump integrand $\chi_t(z)$ appearing in \eqref{eq:MRP}. Consequently, not every contingent claim $H$ can be represented as the terminal value of a self-financing strategy involving only the money-market account and the underlying stock.

This establishes market incompleteness and illustrates an important distinction: the predictable representation property of the underlying filtration does not by itself imply market completeness. What is required for completeness is that the martingale integrands appearing in the representation of every contingent claim can be generated by self-financing strategies in the traded assets. In the present model, the continuously distributed jump mark produces an infinite-dimensional family of jump-risk directions, whereas trading in the underlying generates only the single jump-response function $z\mapsto e^z-1$; see, for example, \cite[Chapter~9]{ContTankov2004}.

It is worth distinguishing the preceding market-completeness argument from
the classical literature on the predictable representation property of a single driving martingale. For Brownian filtrations, the martingale representation theorem provides the familiar representation with respect to Brownian motion \cite{Revuz1999}. Related representation questions have also been investigated for discontinuous martingales. Chou and Meyer \cite{Chou1975}, Yor and Sam Lazaro \cite{Yor1978}, and subsequent work discuss conditions under which particular jump martingales possess a predictable representation property, while examples such as the Az\'ema martingale show that discontinuous martingales may also generate filtrations with suitable representation properties; see, for example, \cite{Protter1999}.

These results concern the representation properties of the driving martingales and their filtrations. They should not be confused with market
completeness in the present TTP--SVJD setting. Here, even when martingales in $\mathbf F$ admit a representation with respect to the Brownian motions and the compensated marked random measure, completeness would additionally require these risk directions to be spanned by the traded securities.

In the present framework, this spanning condition fails. The second Brownian direction is unspanned when $|\rho|<1$, and, more fundamentally, the continuous jump mark gives rise to an infinite-dimensional space of jump integrands. Therefore, a finite family of traded securities cannot in general replicate every contingent claim measurable with respect to the full filtration.

The preceding structural argument can be formalized by the following result,
which establishes the incompleteness of the exact continuous-mark TTP--SVJD
market \eqref{eq:P-stock}--\eqref{eq:P-TTP}.

\begin{proposition}[Incompleteness of the exact TTP--SVJD market]
	Let $\mathbb Q\sim\mathbb P$ be an equivalent martingale measure preserving
	the continuous-mark TTP--SVJD structure, and assume that
	$\nu^{\mathbb Q}$ has a non-zero non-atomic component {(this is automatic for the TTP compensator \eqref{eq:Qttp}, which is absolutely continuous)} on
	$
	E=(-\infty,-x_-]\cup[x_+,\infty).
	$
	Consider a market consisting of the money-market account and a finite number
	$m<\infty$ of risky securities whose discounted martingale parts have jump
	responses
	$
	\gamma_j(t,z)$, $j=1,\ldots,m$,
	measurable with respect to the same jump mark $z$.
	
	Then this market is not complete with respect to the full filtration
	$\mathbf F${: there exists $H\in L^2(\mathcal F_T,\mathbb Q)$ which is not the terminal value of any self-financing strategy with square-integrable discounted gain process}.
\end{proposition}

\begin{proof}
	Fix $m<\infty$ traded risky assets\footnote{A natural example is a European option written on the underlying stock with market value $C_t=C(t,S_t,V_t)$. Although the terminal payoff of a vanilla option may depend only on $S_T$, its pre-maturity value generally depends on both the stock price and the stochastic variance.} whose discounted prices satisfy, under $\Qq$,
	\begin{equation}\label{int}
		\dd \widetilde X_t^j
		=\sigma_{j1,t}\dd B_t^{1,\Qq}
		+\sigma_{j2,t}\dd B_t^{2,\Qq}
		+\int_E\gamma_j(t,z)\tmuQ(\dd t,\dd z),
		\quad j=1,\dots,m,
	\end{equation}
	where $\sigma_{j1},\sigma_{j2}$ are predictable processes and $\gamma_j$ is a predictable function such that
	\[
	\E^{\Qq}\Big[\int_{0}^{T}\Big\{|\sigma_{j1,t}|^2 + |\sigma_{j2,t}|^2 +\int_E |\gamma_j(t,z)|^2 \nuQ(\dd z)\Big\}\dd t\Big]<\infty,\quad j=1,\ldots,m.
	\]
	Hence each $\widetilde X^j$ is a square-integrable $\Qq$-martingale and $\gamma_j(\omega,t,\cdot)\in\mathbb{L}^2(E,\nuQ)$ for $(\Qq\otimes \dd t)$-almost every $(\omega,t)$. For such $(\omega,t)$ let
	\[
	\mathfrak{B}^{(\omega,t)}=\operatorname{span}\{\gamma_1(\omega,t,\cdot),\ldots,\gamma_m(\omega,t,\cdot)\}\subset\mathbb{L}^2(E,\nuQ),
	\qquad \dim \mathfrak{B}^{(\omega,t)}\leq m .
	\]
	
	\emph{Step 1: $\mathbb{L}^2(E,\nuQ)$ is infinite-dimensional.} Since $\nuQ$ has a non-zero non-atomic component, there exist pairwise disjoint Borel sets $(A_k)_{k\geq1}$ of $E$ with $0<\nuQ(A_k)<\infty$; for the TTP compensator one may simply take $A_k=[x_++k-1,\,x_++k)$. The normalized indicators
	\[
	e_k(z)=\frac{\1_{A_k}(z)}{\sqrt{\nuQ(A_k)}},\quad k\geq1,
	\]
	form an orthonormal family in $\mathbb{L}^2(E,\nuQ)$.
	
	\emph{Step 2: a direction that cannot be spanned.} A subspace of dimension at most $m$ cannot contain $m+1$ orthonormal vectors. Therefore, for almost every $(\omega,t)$, at least one of $e_1,\ldots,e_{m+1}$ does not belong to $\mathfrak{B}^{(\omega,t)}$. The sets
	\[
	D_k=\big\{(\omega,t):\ e_k\notin \mathfrak{B}^{(\omega,t)}\big\},\quad k=1,\ldots,m+1,
	\]
	are predictable (the $\mathbb{L}^2(E,\nuQ)$-distance from $e_k$ to $\mathfrak{B}^{(\omega,t)}$ is a measurable function of the Gram matrix of $(e_k,\gamma_1,\ldots,\gamma_m)$) and they cover $\Omega\times[0,T]$ up to a $(\Qq\otimes \dd t)$-null set. Consequently there exists $k_0\leq m+1$ such that $(\Qq\otimes \dd t)(D_{k_0})>0$.
	
	\emph{Step 3: a non-attainable claim.} Consider
	\[
	H=\int_0^T\int_E e_{k_0}(z)\,\tmuQ(\dd t,\dd z),
	\]
	which belongs to $L^2(\mathcal F_T,\Qq)$, with $\E^{\Qq}[H]=0$ and $\E^{\Qq}[H^2]=T$. In the representation \eqref{eq:MRP} of $H$, the Brownian integrands vanish and the jump integrand is $\chi_t(z)=e_{k_0}(z)$.
	
	Suppose that $H$ is attainable: there exist $c\in\R$ and a predictable strategy $\varphi=(\varphi^1,\ldots,\varphi^m)$ whose discounted gain process
	\begin{equation*}
		\begin{split}
			\widetilde V_t&=\sum_{j=1}^m \int_0^t\varphi^j_s\, \dd \widetilde X_s^j
			=\int_0^t\Big(\sum_{j=1}^m\sigma_{j1,s}\varphi^j_s\Big)\dd B_s^{1,\Qq}
			+\int_0^t\Big(\sum_{j=1}^m\sigma_{j2,s}\varphi^j_s\Big)\dd B_s^{2,\Qq}
		+\int_0^t\int_E\Big[\sum_{j=1}^m\gamma_j(s,z)\varphi^j_s\Big]\tmuQ(\dd s,\dd z)
		\end{split}
	\end{equation*}
	is a square-integrable $\Qq$-martingale with $H=c+\widetilde V_T$. By uniqueness of the integrands in \eqref{eq:MRP}, $c=0$ and
	\[
	e_{k_0}(z)=\sum_{j=1}^m\gamma_j(\omega,t,z)\,\varphi_t^j(\omega)
	\quad\text{for }(\Qq\otimes \dd t\otimes\nuQ)\text{-almost every }(\omega,t,z).
	\]
	By Fubini's theorem, $e_{k_0}\in\mathfrak{B}^{(\omega,t)}$ for $(\Qq\otimes \dd t)$-almost every $(\omega,t)$, which contradicts $(\Qq\otimes \dd t)(D_{k_0})>0$. Hence $H$ is not attainable and the market is incomplete.
\end{proof}

The unspanned Brownian direction $B^{2,\mathbb{Q}}$ provides an additional source of incompleteness unless a volatility-sensitive traded asset spans it. Indeed, if the only risky traded asset is the stock \eqref{eq:P-stock}, then a self-financing portfolio can generate Brownian exposure only in the direction \(B^{1,\mathbb{Q}}\). It cannot generate an arbitrary coefficient in front of \(B^{2,\mathbb{Q}}\). For a generic claim, the martingale representation \eqref{eq:MRP} may contain
$$ \int_0^T \phi_t\,dB_t^{2,\mathbb{Q}}.
$$
If no traded asset $j=1,\cdots,m$ has a nonzero {$\sigma_{j2}$}, there is no way to match this term.

\subsubsection{Approximate completion and preservation of the exact model}

The impossibility of finite exact completion does not preclude approximate market-completion procedures. A natural approach is to partition the mark
space,
\[
E=A_1^{(n)}\cup\cdots\cup A_n^{(n)},
\]
replace the continuously distributed jump mark by representative values $d_1^{(n)},\ldots,d_n^{(n)}$, and approximate the jump component by a finite collection of Poisson risk factors. This is the basic idea underlying Jensen's complete-market approximation \cite{Jensen1999}. Mina et al.
\cite{Mina2015} similarly discretize a continuous jump distribution and add traded options to complete the resulting approximate market, while Le\'on et al. \cite{Leon2002} establish convergence results for simple L\'evy approximations of compound-Poisson models with continuously distributed jump sizes. He et al. \cite{He2006} also show how traded options can reduce jump-risk exposure, while emphasizing that finite-dimensional hedging remains approximate when jump sizes vary continuously.

Such constructions are mathematically useful, but they replace the original continuous-mark model by a sequence of finite-factor approximations. In the present setting, this would alter precisely the continuous positive and negative TTP tails that are central to the actuarial interpretation of the Athena payoff. We therefore retain the exact continuous-mark TTP--SVJD model and its inherent market incompleteness, and construct the corresponding family of equivalent martingale measures directly.

\subsection{Equivalent changes of measure}
\label{sec:EMM}

Having established that the exact TTP--SVJD market is incomplete, we now construct the family of probability measures equivalent to $\mathbb P$ under which the discounted underlying is a local martingale. The change of measure must account simultaneously for the Brownian sources of risk and for the marked jump component.

{The resulting measure, denoted by $\Qq$, will serve as the pricing rule of the model.}

Let $\eta=(\eta^1_t,\eta^2_t)_{0\leq t\leq T}$ be an
{$\mathbf F$}-predictable $\mathbb R^2$-valued process (Brownian market-price-of-risk kernel) and let
\[
Y:\Omega\times[0,T]\times E\longrightarrow(0,+\infty)
\]
be predictable (jump likelihood-ratio kernel). {Throughout, $B^{\Pp}=(B^{1,\Pp},B^{2,\Pp})^\top$.}

Define the density process
\begin{align}
	\mathcal{L}_t
	={}&\exp\left(
	-\int_0^t\eta_s^\top\dd B_s^{\Pp}
	-\frac12\int_0^t\|\eta_s\|^2\dd s
	\right)
	\nonumber\\
	&\times
	\exp\left(
	\int_0^t\int_E\log Y_s(z)\,\PRM(\dd s,\dd z)
	-\int_0^t\int_E\big(Y_s(z)-1\big)\nuP(\dd z)\dd s
	\right).
	\label{eq:density}
\end{align}

\paragraph*{Admissibility of the density process.}
Let
\[
M_t
=
-\int_0^t\eta_s^\top dB_s^{\Pp}
+
\int_0^t\int_E
\bigl(Y_s(z)-1\bigr)
\widetilde\mu^{\Pp}(ds,dz),
\]
so that the candidate Radon--Nikodym density \eqref{eq:density} is
$\mathcal{L}=\mathcal E(M)$, where $\mathcal E(M)$ denotes the stochastic exponential of $M$. We assume that $\eta$ is predictable and
square-integrable on $[0,T]$, that $Y$ is predictable and strictly
positive, and that
\begin{equation}
	\E^{\Pp}\!\left[
	\exp\!\left\{
	\frac12\int_0^T\|\eta_t\|^2dt
	+
	\int_0^T\int_E
	\left(
	Y_t(z)\log Y_t(z)-Y_t(z)+1
	\right)
	\nu^{\Pp}(dz)dt
	\right\}
	\right]
	<\infty.
	\label{eq:LM-condition}
\end{equation}

This is a standard L\'epingle--M\'emin-type sufficient condition for
the stochastic exponential $\mathcal E(M)$ to be a true martingale
\cite{LepingleMemin1978}. Consequently, provided
\eqref{eq:LM-condition} holds,
$
\E^{\Pp}[\mathcal L_T]=1.
$
Moreover, since $Y_t(z)>0$, the jumps of $M$ satisfy
$
\Delta M_t=Y_t(z)-1>-1,
$
so that $\mathcal L_t>0$. Hence
$
\frac{d\Qq}{d\Pp}\Big|_{\mathcal F_T}
=
\mathcal L_T
$
defines a probability measure equivalent to $\Pp$.

At this stage, condition \eqref{eq:LM-condition} is used only as a
sufficient admissibility hypothesis. The kernels
$(\eta^1,\eta^2,Y)$ have not yet been fully specified, and their
admissibility must therefore be verified once the structure-preserving
kernels are selected. This verification is carried out in
Section~\ref{sec:admissibility} below. In particular, the jump
contribution can be checked directly for the TTP-to-TTP kernel, whereas
the Brownian contribution requires additional conditions because the
resulting kernels generally involve inverse powers of $\sqrt{V_t}$.

Under $\Qq$, Girsanov's theorem gives two new Brownian motions under $\mathbb{Q}$:
\begin{equation}
	\dd B_t^{i,\Qq}=\dd B_t^{i,\Pp}+\eta_t^i\dd t,
	\qquad i=1,2,
	\label{eq:BrownianGirsanov}
\end{equation}
and changes the compensator of the marked Poisson random measure to
\begin{equation}
	\nu_t^{\Qq}(\dd z)\dd t
	=Y_t(z)\nuP(\dd z)\dd t.
	\label{eq:jumpGirsanov}
\end{equation}
Hence
$
\tmuQ(\dd t,\dd z)
=\PRM(\dd t,\dd z)-\nu_t^{\Qq}(\dd z)\dd t
$
is a $\Qq$-martingale random measure.

This is the continuous-mark analogue of the jump-intensity transformation described by Runggaldier \cite{Runggaldier2003}. In a simple Poisson model, one free intensity-change parameter remains after imposing the martingale condition, producing infinitely many equivalent martingale measures. With continuously distributed marks, the freedom is larger because the risk premium is represented by the positive function $Y_t(z)$.

%\begin{remark}
For completeness, local equivalence of the marked-point-process
components may also be expressed through the Hellinger-type condition
\begin{equation*}
	\int_0^T\int_E
	\left(\sqrt{Y_t(z)}-1\right)^2
	\nu^{\Pp}(dz)\,dt
	<+\infty.
\end{equation*}
In the present compound-Poisson setting,
$\nu^{\Pp}(E)=\lambda^{\Pp}<\infty$, so the jump-integrability
requirements are considerably simpler than in the infinite-activity case.
For instance, they are immediately satisfied when the positive kernel
$Y$ is bounded above and bounded away from zero; see
\cite[Chapter~9]{ContTankov2004}.

The structure-preserving TTP-to-TTP kernel introduced below is, however,
not necessarily bounded. Consequently, the preceding bounded-kernel
criterion is not used to establish admissibility in the present model.
Instead, the relevant jump-integrability condition is verified directly
for the selected TTP kernel in
Section~\ref{sec:admissibility} below.
%\end{remark}

\subsection{Common Jump-support thresholds selection under $\Pp$ and $\Qq$}
The physical and risk-neutral tail parameters need not coincide. The
equivalent change of measure may alter the jump intensity, the relative
probability of positive and negative jumps, and the tail-shape and tempering
parameters.

However, when $x_+$ and $x_-$ are interpreted as essential support
boundaries, equivalence requires the same jump regions to remain possible
under both measures. Under this interpretation, the jump size is written as \(Z=X_+\) for an upward jump and \(Z=-X_-\) for a downward jump, with \(X_+\geq x_+\) and \(X_-\geq x_-\). The quantities \(x_+\) and \(x_-\) therefore define the smallest jump magnitudes represented by the jump component of the model. They are part of the specification of the state space of jump amplitudes rather than parameters describing the probability weights assigned to those amplitudes.

\begin{lemma}[Invariance of the jump support]\label{lem:support}
	Let $\Qq\sim\Pp$ on $\mathcal F_T$ and suppose that, under $\Qq$, the random measure $\mu$ has the deterministic compensator $\nuQ(\dd z)\,\dd t$, where $\nuQ$ is a finite measure on $\R\setminus\{0\}$. Then $\nuQ$ and $\nuP$ are equivalent. In particular, if $\nuP$ and $\nuQ$ are both of the TTP form \eqref{eq:P-TTP}, with $p^{\Pp},p^{\Qq}\in(0,1)$ and thresholds $(x_+^{\Pp},x_-^{\Pp})$ and $(x_+^{\Qq},x_-^{\Qq})$, then
	\[
	x_+^{\Qq}=x_+^{\Pp},\qquad x_-^{\Qq}=x_-^{\Pp}.
	\]
\end{lemma}

\begin{proof}
	Let $\mathbb M\in\{\Pp,\Qq\}$. Under $\mathbb M$, $\mu$ is a Poisson random measure with intensity $\nu^{\mathbb M}(\dd z)\,\dd t$, so that for every Borel set $A$ the number $\mu((0,T]\times A)$ of jumps with mark in $A$ is Poisson distributed with parameter $T\nu^{\mathbb M}(A)$. Hence
	\[
	\mathbb M\big(\mu((0,T]\times A)\geq1\big)=1-e^{-T\nu^{\mathbb M}(A)},
	\]
	which vanishes if and only if $\nu^{\mathbb M}(A)=0$. Since $\Pp$ and $\Qq$ have the same null sets on $\mathcal F_T$, we obtain $\nuP(A)=0\Leftrightarrow\nuQ(A)=0$. For TTP measures the density is strictly positive exactly on $(-\infty,-x_-^{\mathbb M}]\cup[x_+^{\mathbb M},\infty)$. If, for instance, $x_+^{\Qq}<x_+^{\Pp}$, the set $A=[x_+^{\Qq},x_+^{\Pp})$ satisfies $\nuQ(A)>0=\nuP(A)$, a contradiction; the other cases are symmetric.
\end{proof}

Lemma~\ref{lem:support} clarifies the role of the thresholds.
The modelling choice consists in interpreting $x_+$ and $x_-$ as structural
support boundaries rather than as statistical thresholds chosen, for example,
as the points beyond which a tail approximation is fitted. Once the structural
interpretation is adopted, their equality under $\Pp$ and $\Qq$ is forced by
measure equivalence. This does not imply equality of the jump laws: the
measure-dependent parameters
\[
\lambda^{\mathbb M},\quad
p^{\mathbb M},\quad
\alpha_\pm^{\mathbb M},\quad
\beta_\pm^{\mathbb M},
\qquad
\mathbb M\in\{\Pp,\Qq\},
\]
may still differ. In the sequel we therefore write the common structural
support thresholds simply as $x_+$ and $x_-$.

\subsubsection{Preserving the TTP family under the pricing measure}

For empirical interpretability and subsequent market calibration, it is
useful to require that the risk-neutral jump law remain within the same
TTP family. Let the target risk-neutral L\'evy measure be
\[
\nuQ(\dd z)=\lambda^{\Qq}F_Z^{\Qq}(\dd z)
=\lambda^{\Qq}f_Z^{\Qq}(z)\dd z,
\]
with
\begin{align}
	f_Z^{\Qq}(z)
	={}&p^{\Qq}C_+^{\Qq}z^{-(\alpha_+^{\Qq}+1)}e^{-\beta_+^{\Qq}z}\1_{\{z\ge x_+\}}
	+(1-p^{\Qq})C_-^{\Qq}|z|^{-(\alpha_-^{\Qq}+1)}e^{-\beta_-^{\Qq}|z|}\1_{\{z\le -x_-\}}.
	\label{eq:Qttp}
\end{align}
Assume that $F_Z^{\Pp}$ and $F_Z^{\Qq}$ have the same support and strictly positive densities on that support. A direct calibration-compatible choice of jump kernel is then
\begin{equation}
	Y(z)
	=\frac{\dd\nuQ}{\dd\nuP}(z)
	=\frac{\lambda^{\Qq}f_Z^{\Qq}(z)}{\lambda^{\Pp}f_Z^{\Pp}(z)}.
	\label{eq:Yratio}
\end{equation}
Provided that the admissibility conditions for \eqref{eq:density} are
satisfied, this construction maps the physical jump compensator into the
target risk-neutral TTP compensator exactly and is consistent with the
change-of-measure results for jump processes discussed in
\cite[Proposition~9.6]{ContTankov2004}.

This point is useful conceptually: the physical and risk-neutral tail parameters need not be identical. The measure change can alter the jump intensity, the positive-jump probability, and the positive and negative tail shapes, while equivalence requires that the two measures agree on null events. In particular, preserving the same support $E$ ensures that both measures allow the same possible jump sizes.

The preservation of the TTP family under the change of measure is therefore
a deliberate structure-preserving restriction on the admissible class of
equivalent martingale measures. It avoids introducing an unrestricted
risk-neutral jump law while retaining enough flexibility for the market to
reprice both the frequency and the severity of positive and negative jumps.
Importantly, the parameters preserve the same economic interpretation under
$\mathbb P$ and $\mathbb Q$, so that differences between
$\lambda^{\mathbb P}$ and $\lambda^{\mathbb Q}$,
$p^{\mathbb P}$ and $p^{\mathbb Q}$, and the corresponding tail parameters
$\alpha_\pm$ and $\beta_\pm$ can be interpreted as manifestations of jump-risk
premia rather than as changes in the underlying model architecture.

This structure is also particularly convenient for subsequent empirical
implementation. Historical data may be used to characterize the physical
jump dynamics under $\mathbb P$, whereas liquid derivative prices may be used
to identify the corresponding risk-neutral characteristics under $\mathbb Q$.
The common TTP parametrization therefore provides a transparent bridge between
physical tail estimation and market-based pricing, while preserving the
continuous two-tail structure that is central to the actuarial interpretation
of Athena autocalls.

\subsubsection{The martingale condition for the stock}

Set
$
a^{\Pp}
:=\int_E(e^z-1)\nuP(\dd z)
=\lambda^{\Pp}\kappa_Z^{\Pp},
$
and
$
a^{\Qq}
:=\int_E(e^z-1)\nuQ(\dd z)
=\lambda^{\Qq}\kappa_Z^{\Qq}.
$
Using
$
\dd B_t^{1,\Pp}
=\dd B_t^{1,\Qq}-\eta_t^1\dd t,
$
the raw-jump physical dynamics \eqref{eq:P-stock} become, under $\Qq$,
\[
\frac{\dd S_t}{S_{t-}}
=
\left(b_t^{\Pp}-q_t-a^{\Pp}-\sqrt{V_t}\eta_t^1\right)\dd t
+\sqrt{V_t}\dd B_t^{1,\Qq}
+\int_E(e^z-1)\PRM(\dd t,\dd z).
\]
For the dividend-adjusted discounted stock to be a $\Qq$-local martingale, the raw-jump drift must equal $r_t-q_t-a^{\Qq}$. Therefore
\begin{equation}
	b_t^{\Pp}-a^{\Pp}-\sqrt{V_t}\eta_t^1
	=r_t-a^{\Qq}.
	\label{eq:stockmartcond}
\end{equation}
Equivalently,
\begin{equation}
	\eta_t^1
	=\frac{b_t^{\Pp}-r_t-a^{\Pp}+a^{\Qq}}{\sqrt{V_t}}.
	\label{eq:eta1}
\end{equation}
The stock martingale condition therefore links the physical equity premium, the Brownian diffusion-risk premium, and the change in the compensator of the jump component.

\subsubsection{The volatility-risk premium and preservation of the square-root variance dynamics}

Under $\Qq$, define
$
W_t^{S,\Qq}=B_t^{1,\Qq},
$
and
$
W_t^{V,\Qq}
=\rho B_t^{1,\Qq}+\sqrt{1-\rho^2}B_t^{2,\Qq}.
$
Quadratic covariation is invariant under an equivalent drift change, hence
$
\dd\langle W^{S,\Qq},W^{V,\Qq}\rangle_t=\rho\,\dd t.
$
Moreover,
\[
\dd W_t^{V,\Pp}
=\dd W_t^{V,\Qq}
-\left(\rho\eta_t^1+\sqrt{1-\rho^2}\eta_t^2\right)\dd t.
\]
Substituting into \eqref{eq:P-variance} yields
\begin{align}
	\dd V_t
	={}&\Big[
	\kappa_V^{\Pp}(\theta_V^{\Pp}-V_t)
	-\xi_V\sqrt{V_t}
	\big(\rho\eta_t^1+\sqrt{1-\rho^2}\eta_t^2\big)
	\Big]\dd t
	+\xi_V\sqrt{V_t}\,\dd W_t^{V,\Qq}.
	\label{eq:VunderQgeneral}
\end{align}
To preserve the Heston/CIR functional form under $\Qq$, choose the volatility-risk-premium kernel so that
\begin{equation}
	\rho\eta_t^1+\sqrt{1-\rho^2}\eta_t^2
	=
	\frac{
		\kappa_V^{\Pp}(\theta_V^{\Pp}-V_t)
		-\kappa_V^{\Qq}(\theta_V^{\Qq}-V_t)
	}{\xi_V\sqrt{V_t}}.
	\label{eq:volprem}
\end{equation}
Then
\begin{equation*}
	\dd V_t
	=\kappa_V^{\Qq}(\theta_V^{\Qq}-V_t)\dd t
	+\xi_V\sqrt{V_t}\,\dd W_t^{V,\Qq}.
	\label{eq:VQ}
\end{equation*}
In practical stochastic-volatility modelling, one often imposes an affine volatility-risk premium precisely to preserve the square-root form. Bates follows this risk-adjustment philosophy: the volatility and jump risks are systematic, risk-adjusted dynamics are specified, and the relevant parameters are inferred from option prices \cite{Bates1996}. Naik similarly studies option valuation when volatility risk is systematic rather than automatically diversifiable \cite{Naik1993}.

\subsubsection{Admissibility of the structure-preserving kernels}\label{sec:admissibility}

The kernels $(\eta^1,\eta^2,Y)$ given by \eqref{eq:Yratio}, \eqref{eq:eta1} and \eqref{eq:volprem} must still be shown to generate a true martingale density, since condition \eqref{eq:LM-condition} has so far only been assumed. We treat the jump part and the Brownian part separately.

\paragraph*{Jump part.} For the TTP-to-TTP kernel \eqref{eq:Yratio},
\begin{equation}
	Y(z)=
	\begin{cases}
		\dfrac{\lambda^{\Qq}p^{\Qq}C_+^{\Qq}}{\lambda^{\Pp}p^{\Pp}C_+^{\Pp}}\;
		z^{\alpha_+^{\Pp}-\alpha_+^{\Qq}}\,
		e^{-(\beta_+^{\Qq}-\beta_+^{\Pp})z},
		& z\geq x_+,\\[4mm]
		\dfrac{\lambda^{\Qq}(1-p^{\Qq})C_-^{\Qq}}{\lambda^{\Pp}(1-p^{\Pp})C_-^{\Pp}}\;
		|z|^{\alpha_-^{\Pp}-\alpha_-^{\Qq}}\,
		e^{-(\beta_-^{\Qq}-\beta_-^{\Pp})|z|},
		& z\leq -x_-,
	\end{cases}
	\label{eq:Y-explicit}
\end{equation}
which is strictly positive and finite on $E$ as soon as $p^{\Pp},p^{\Qq}\in(0,1)$. This kernel is deterministic but in general \emph{unbounded}: this happens, for example, when $\beta_-^{\Qq}<\beta_-^{\Pp}$, the empirically relevant case of a heavier risk-neutral left tail. Nevertheless,
\begin{equation*}
	\begin{split}
		\int_E Y(z)\,\nuP(\dd z)&=\lambda^{\Qq}<\infty,\\
		\int_E\big(Y\log Y-Y+1\big)(z)\,\nuP(\dd z)
		&=\int_E\log Y(z)\,\nuQ(\dd z)-\lambda^{\Qq}+\lambda^{\Pp}<\infty,
	\end{split}
\end{equation*}
because $|\log Y(z)|\leq c\,(1+|z|)$ on $E$ and $\int_E|z|\,\nuQ(\dd z)<\infty$. The jump part of \eqref{eq:LM-condition} is therefore a finite deterministic constant, and the jump factor of $\mathcal L$ is a true $\Pp$-martingale without any further assumption.

\paragraph*{Brownian part.} With constant jump parameters, \eqref{eq:eta1} and \eqref{eq:volprem} give
\[
\eta_t^1=\frac{b_t^{\Pp}-r_t-a^{\Pp}+a^{\Qq}}{\sqrt{V_t}},
\qquad
\eta_t^2=\frac{1}{\sqrt{1-\rho^2}}
\left[
\frac{\kappa_V^{\Pp}\theta_V^{\Pp}-\kappa_V^{\Qq}\theta_V^{\Qq}
	+(\kappa_V^{\Qq}-\kappa_V^{\Pp})V_t}{\xi_V\sqrt{V_t}}
-\rho\,\eta_t^1
\right].
\]
Both kernels involve $1/\sqrt{V_t}$. The Novikov-type exponential moment in \eqref{eq:LM-condition} is then not directly verifiable, and may fail, because $\int_0^TV_t^{-1}\dd t$ possesses exponential moments only of small order. We therefore impose the following explicit conditions, under which the
Brownian part of the density is admissible.

\medskip
\noindent\textbf{Assumption (A).}
\begin{enumerate}
	\item[(i)] $|\rho|<1$.
	\item[(ii)] The physical equity premium has the form
	$
	b_t^{\Pp}-r_t=a^{\Pp}-a^{\Qq}+\eta_S V_t
	$
	for some constant $\eta_S\in\R$, so that $\eta_t^1=\eta_S\sqrt{V_t}$.
	\item[(iii)] For $\mathbb M\in\{\Pp,\Qq\}$: $\kappa_V^{\mathbb M}>0$, $\theta_V^{\mathbb M}>0$ and $2\kappa_V^{\mathbb M}\theta_V^{\mathbb M}\geq\xi_V^2$.
\end{enumerate}
\medskip

Under Assumption (A), the Brownian kernel is a function of the variance alone,
\[
\eta_t^1=\eta_S\sqrt{V_t},
\qquad
\eta_t^2=\frac{1}{\sqrt{1-\rho^2}}
\left[
\frac{\kappa_V^{\Pp}\theta_V^{\Pp}-\kappa_V^{\Qq}\theta_V^{\Qq}}{\xi_V\sqrt{V_t}}
+\Big(\frac{\kappa_V^{\Qq}-\kappa_V^{\Pp}}{\xi_V}-\rho\,\eta_S\Big)\sqrt{V_t}
\right],
\]
which is a market price of risk of extended affine type. Since, by (iii), the variance process does not reach zero under either dynamics, the Brownian stochastic exponential in \eqref{eq:density} is a true $\Pp$-martingale; see \cite{Cheridito2007}. When $\kappa_V^{\Pp}\theta_V^{\Pp}=\kappa_V^{\Qq}\theta_V^{\Qq}$, one recovers the classical Heston/Bates specification, in which both kernels are proportional to $\sqrt{V_t}$.

\textbf{Conclusion.} The Brownian factor of $\mathcal L_T$ is measurable with respect to the Brownian motions, the jump factor is measurable with respect to the random measure $\mu$, and these are independent under $\Pp$. Hence $\E^{\Pp}[\mathcal L_T]$ is the product of the two expectations, both equal to one, so that $\mathcal L$ is a true martingale and $\Qq\sim\Pp$ on $\mathcal F_T$. Note that item (ii) also shows that the physical drift is not arbitrary: with constant parameters under both measures, the equity premium is the sum of a jump-risk premium $a^{\Pp}-a^{\Qq}$ and a diffusive premium proportional to the variance.

\medskip

Finally, we point out that when $\Pp$ and $\Qq$ are constructed on the same stochastic basis by an equivalent Girsanov change of drift and compensator, quadratic-variation characteristics are not freely changed. In the specification above, $V_0$, $\xi_V$, and $\rho$ are naturally common to the two measures, while the variance drift parameters $(\kappa_V,\theta_V)$ may differ because of the volatility-risk premium. The jump compensator, and hence $\lambda$, $p$, $\alpha_\pm$, and $\beta_\pm$, may change through $Y(z)$. This is more restrictive and more structurally informative than treating all physical and risk-neutral parameters as unrelated vectors.

Under the pricing measure $\Qq$\footnote{The procedure for choosing such a measure will be specified below.}, the jump compensator is
$
\nuQ(\dd z)\dd t
=\lambda^{\Qq}F_Z^{\Qq}(\dd z)\dd t,
$
where $F_Z^{\Qq}$ is the calibrated two-tail tempered-Pareto law, and
\begin{equation}\label{new.kappa}
	\kappa_Z^{\Qq}
	=\E^{\Qq}[e^Z-1]
	=\int_E(e^z-1)F_Z^{\Qq}(\dd z).
\end{equation}
The final pricing dynamics are therefore
\begin{equation}
	\frac{\dd S_t}{S_{t-}}
	=
	\left(r_t-q_t-\lambda^{\Qq}\kappa_Z^{\Qq}\right)\dd t
	+\sqrt{V_t}\,\dd W_t^{S,\Qq}
	+\int_E(e^z-1)\PRM(\dd t,\dd z),
	\label{eq:finalS}
\end{equation}
and
\begin{equation}
	\dd V_t
	=\kappa_V^{\Qq}(\theta_V^{\Qq}-V_t)\dd t
	+\xi_V\sqrt{V_t}\,\dd W_t^{V,\Qq},
	\quad
	\dd\langle W^{S,\Qq},W^{V,\Qq}\rangle_t=\rho\,\dd t.
	\label{eq:finalV}
\end{equation}
Equivalently, in compensated form,
\begin{equation*}
	\frac{\dd S_t}{S_{t-}}
	=(r_t-q_t)\dd t
	+\sqrt{V_t}\,\dd W_t^{S,\Qq}
	+\int_E(e^z-1)\tmuQ(\dd t,\dd z).
	\label{eq:finalcomp}
\end{equation*}
Consequently,
$
\left(
\exp\!\left[-\int_0^t(r_s-q_s)\dd s\right]S_t
\right)_{0\le t\le T}
\text{ is a }\Qq\text{-local martingale},
$
{and in fact a true martingale. Indeed, under \textbf{Assumption~(A)} of Section~\ref{sec:admissibility}, the Brownian motions and the Poisson random measure remain independent under $\Qq$, so that the discounted price is the product of a Heston-type stochastic exponential, which is a true martingale, and of an independent compound-Poisson exponential martingale, which is integrable because $\int_E e^{z}\,\nuQ(\dd z)<\infty$ under \eqref{eq:beta-positive-admissibility}.}

\subsubsection{Explicit computation of $\kappa_Z^\Qq$}
Under the pricing measure $\mathbb Q$,
\[
\mathbb Q(Z>0)=p^{\mathbb Q},
\quad
\mathbb Q(Z<0)=1-p^{\mathbb Q},
\]
and the jump mark admits the mixture representation
\begin{equation}
	Z=
	\begin{cases}
		X_+, & \text{with probability }p^{\mathbb Q},\\
		-X_-, & \text{with probability }1-p^{\mathbb Q},
	\end{cases}
	\label{eq:Z-mixture-Q}
\end{equation}
where the conditional distributions of $X_+$ and $X_-$ are now those
induced by $\mathbb Q$.

Compared with \eqref{eq:Z-mixture}, the random variables $Z$, $X_+$ and
$X_-$ are defined on the same underlying measurable space under
$\mathbb P$ and $\mathbb Q$. What changes under the equivalent change of
measure is their probability law, not the underlying random variables
themselves{; hence} the conditional laws of $X_+$ and $X_-$ may also differ
between the two measures.

Note that, in general,
$
p^{\mathbb Q}\neq p^{\mathbb P}.
$
Indeed, let
$
E_+=[x_+,\infty)$, and $E_-=(-\infty,-x_-]$, so that $E=E_-\cup E_+$. Under a probability measure
$\mathbb M\in\{\mathbb P,\mathbb Q\}$, the positive- and negative-jump
intensities are
\[
\lambda_+^{\mathbb M}
=
\nu^{\mathbb M}(E_+)
=
\lambda^{\mathbb M}p^{\mathbb M},
\quad
\lambda_-^{\mathbb M}
=
\nu^{\mathbb M}(E_-)
=
\lambda^{\mathbb M}(1-p^{\mathbb M}).
\]
Hence $p^{\mathbb M}$ should be interpreted as the conditional probability
that a jump is positive, given that a jump occurs, whereas
$\lambda^{\mathbb M}p^{\mathbb M}$ determines the corresponding positive-jump
arrival intensity.

Using the jump kernel produced by the equivalent change of measure \eqref{eq:Yratio}, we have
\[
\nu^{\mathbb Q}(dz)
=
Y(z)\nu^{\mathbb P}(dz),
\quad
Y(z)>0,
\]
and therefore
\[
p^{\mathbb Q}
=
\frac{\nu^{\mathbb Q}(E_+)}
{\nu^{\mathbb Q}(E)}
=
\frac{
	\displaystyle\int_{E_+}Y(z)\nu^{\mathbb P}(dz)
}{
	\displaystyle\int_EY(z)\nu^{\mathbb P}(dz)
}.
\]
To illustrate this mechanism, consider the simple case in which the jump
likelihood-ratio kernel is constant on each tail:
\[
Y(z)
=
\begin{cases}
	c_+, & z\in E_+,\\
	c_-, & z\in E_-,
\end{cases}
\quad c_+>0,\quad c_->0.
\]
Then
\[
\nu^{\mathbb Q}(E_+)
=
c_+\nu^{\mathbb P}(E_+)
=
c_+\lambda^{\mathbb P}p^{\mathbb P},
\]
whereas
\[
\nu^{\mathbb Q}(E_-)
=
c_-\nu^{\mathbb P}(E_-)
=
c_-\lambda^{\mathbb P}(1-p^{\mathbb P}).
\]
Consequently,
\[
\lambda^{\mathbb Q}
=
c_+\lambda^{\mathbb P}p^{\mathbb P}
+
c_-\lambda^{\mathbb P}(1-p^{\mathbb P}),
\]
and therefore
\begin{equation}
	p^{\mathbb Q}
	=
	\frac{
		c_+p^{\mathbb P}
	}{
		c_+p^{\mathbb P}
		+
		c_-(1-p^{\mathbb P})
	}.
	\label{eq:pQ-simple-tilt}
\end{equation}
Unless $c_+=c_-$, one generally obtains
$
p^{\mathbb Q}\neq p^{\mathbb P}.
$ This simple example shows explicitly how the equivalent change of measure can
reweight positive and negative jump risk asymmetrically. In financial terms,
the relative distortion between $c_+$ and $c_-$ may be interpreted as one
component of the market price of asymmetric jump risk. Thus, even though $\mathbb Q$ is equivalent to $\mathbb P$, the change of
measure may reweight positive and negative jump regions differently. In
particular, equivalence preserves the admissible jump regions and their null
sets, but it does not preserve the probability mass assigned to these
regions. Under the structure-preserving specification adopted here, the
support boundaries $x_+$ and $x_-$ therefore remain unchanged, while the
relative weights and shapes of the two tails may vary across measures. This piecewise-constant specification \eqref{eq:pQ-simple-tilt} is used only for illustration. It
changes the relative weighting of the positive and negative jump regions but
does not alter the conditional shape of either tail. In the general
TTP--SVJD change of measure considered in this paper, $Y(z)$ may depend on
the jump magnitude $z$, allowing not only $\lambda$ and $p$, but also the
tail-shape and tempering parameters $\alpha_\pm$ and $\beta_\pm$, to differ
between $\mathbb P$ and $\mathbb Q$.

This distinction has a direct financial interpretation. The quantity
$p^{\mathbb P}$ describes the physical relative frequency of upward jumps and
is therefore associated with real-world jump occurrence. By contrast,
$p^{\mathbb Q}$ is a risk-neutral quantity reflecting the market valuation of
positive relative to negative jump risk. The difference between
$p^{\mathbb P}$ and $p^{\mathbb Q}$ is consequently one component of the
jump-risk premium, together with possible changes in the total jump intensity
$\lambda$, the tail indices $\alpha_\pm$, and the tempering parameters
$\beta_\pm$.

The actuarial interpretation follows the same distinction. Under
$\mathbb P$, the positive-jump characteristics contribute to the real-world
distribution of early redemption and effective lifetime, whereas the
negative-jump characteristics contribute to the real-world distribution of
protection-barrier breaches and capital losses. Under $\mathbb Q$, the same
two tails are reweighted for arbitrage-free valuation. Consequently,
risk-neutral probabilities such as
$
\mathbb Q(\tau\leq T)
$
should not be interpreted as forecasts of realized early-redemption
frequencies, just as
$
\mathbb Q(\tau=\infty,\;S_T<B_PS_0)
$
should not be interpreted as a real-world probability of investor loss.

From \eqref{eq:Z-mixture-Q}, we have
\begin{equation}
	\mathbb E^{\mathbb Q}[e^Z]
	=p^{\mathbb Q}\,\mathbb E^\Qq[e^{X_+}]+(1-p^{\mathbb Q})\,\mathbb E^\Qq[e^{-X_-}].
	\label{eq:EZ-mixture}
\end{equation}
For the positive tail,
\begin{align*}
	\mathbb E^\Qq[e^{X_+}]
	&=
	C^\Qq_+\int_{x_+}^{\infty}e^x x^{-\alpha^\Qq_+-1}e^{-\beta^\Qq_+x}dx
	=
	C^\Qq_+\int_{x_+}^{\infty}x^{-\alpha^\Qq_+-1}e^{-(\beta^\Qq_+-1)x}dx.
\end{align*}
A convenient strengthened admissibility condition for the positive tail is
\begin{equation}
	\beta_+^{\Qq}>1.
	\label{eq:beta-positive-admissibility}
\end{equation}
This condition \eqref{eq:beta-positive-admissibility} is deliberately stronger than the minimal requirement for the
finiteness of the first exponential moment. Indeed, in the boundary case
$\beta_+^{\Qq}=1$,
\[
\mathbb E^{\Qq}(e^{X_+})
=
C_+^{\Qq}
\int_{x_+}^{\infty}
x^{-\alpha_+^{\Qq}-1}\,dx
=
\frac{C_+^{\Qq}}{\alpha_+^{\Qq}}
x_+^{-\alpha_+^{\Qq}}
<\infty,
\quad
\alpha_+^{\Qq}>0.
\]
Thus, $\beta_+^{\Qq}=1$ is sufficient for the finiteness of
$\mathbb E^{\Qq}(e^{X_+})$ itself, but places the pricing point $u=1$
exactly at the boundary of the exponential-moment domain.

To make this distinction explicit, define
\[
M_+^{\Qq}(u)
=
\mathbb E^{\Qq}[e^{uX_+}]
=
C_+^{\Qq}
\int_{x_+}^{\infty}
x^{-\alpha_+^{\Qq}-1}
e^{-(\beta_+^{\Qq}-u)x}\,dx.
\]
{For $u<\beta_+^{\Qq}$, the same computation as for the normalizing constant gives the closed form
	\[
	M_+^{\Qq}(u)
	=
	\frac{(\beta_+^{\Qq}-u)^{\alpha_+^{\Qq}}\,
		\Gamma\big(-\alpha_+^{\Qq},(\beta_+^{\Qq}-u)x_+\big)}
	{(\beta_+^{\Qq})^{\alpha_+^{\Qq}}\,
		\Gamma\big(-\alpha_+^{\Qq},\beta_+^{\Qq}x_+\big)},
	\]
	which reduces to \eqref{eq:positive-exponential-moment} at $u=1$.}
When $\beta_+^{\Qq}>1$, the pricing point $u=1$ lies strictly inside the
domain of finiteness of $M_+^{\Qq}$. Consequently, there exists
$\varepsilon>0$ such that
\[
\mathbb E^{\Qq}
\big[
e^{(1+\varepsilon)X_+}
\big]
<\infty.
\]
Moreover, for every integer $k\geq0$,
\[
\mathbb E^{\Qq}
\big[
X_+^k e^{X_+}
\big]
=
C_+^{\Qq}
\int_{x_+}^{\infty}
x^{k-\alpha_+^{\Qq}-1}
e^{-(\beta_+^{\Qq}-1)x}\,dx
<\infty.
\]
By contrast, at the boundary $\beta_+^{\Qq}=1$,
\[
\mathbb E^{\Qq}
\big[
X_+^k e^{X_+}
\big]
<\infty
\quad\Longleftrightarrow\quad
\alpha_+^{\Qq}>k.
\]
Hence higher-order exponentially weighted moments may fail to exist at the
boundary even though the first exponential moment remains finite.

The restriction $\beta_+^{\Qq}>1$ therefore places the pricing point in the
interior of the exponential-moment domain and provides an additional
regularity margin for moment and sensitivity calculations.

Under this condition \eqref{eq:beta-positive-admissibility},
\begin{equation}
	\mathbb E^\Qq[e^{X_+}]
	=
	\frac{(\beta^\Qq_+-1)^{\alpha^\Qq_+}\Gamma\left(-\alpha^\Qq_+, (\beta^\Qq_+-1)x_+\right)}
	{(\beta^\Qq_+)^{\alpha^\Qq_+}\Gamma\left(-\alpha^\Qq_+,\beta^\Qq_+x_+\right)}.
	\label{eq:positive-exponential-moment}
\end{equation}
For the negative tail,
\begin{align*}
	\mathbb E^\Qq[e^{-X_-}]
	&=
	C^\Qq_-\int_{x_-}^{\infty}e^{-x}x^{-\alpha^\Qq_--1}e^{-\beta^\Qq_-x}dx
	=C^\Qq_-\int_{x_-}^{\infty}x^{-\alpha^\Qq_--1}e^{-(\beta^\Qq_-+1)x}dx,
\end{align*}
and therefore
\begin{equation}
	\mathbb E^\Qq[e^{-X_-}]
	=
	\frac{(\beta^\Qq_-+1)^{\alpha^\Qq_-}\Gamma\left(-\alpha^\Qq_-, (\beta^\Qq_-+1)x_-\right)}
	{(\beta^\Qq_-)^{\alpha^\Qq_-}\Gamma\left(-\alpha^\Qq_-,\beta^\Qq_-x_-\right)}.
	\label{eq:negative-exponential-moment}
\end{equation}
Combining \eqref{new.kappa}, \eqref{eq:EZ-mixture}, \eqref{eq:positive-exponential-moment}, and \eqref{eq:negative-exponential-moment}, the martingale correction is
\begin{equation}
	\begin{aligned}
		\kappa^\Qq_Z
		&=
		p^\Qq\,\frac{(\beta^\Qq_+-1)^{\alpha^\Qq_+}\Gamma\left(-\alpha^\Qq_+, (\beta^\Qq_+-1)x_+\right)}
		{(\beta^\Qq_+)^{\alpha^\Qq_+}\Gamma\left(-\alpha^\Qq_+,\beta^\Qq_+x_+\right)} +
		(1-p^\Qq)\,\frac{(\beta^\Qq_-+1)^{\alpha^\Qq_-}\Gamma\left(-\alpha^\Qq_-, (\beta^\Qq_-+1)x_-\right)}
		{(\beta^\Qq_-)^{\alpha^\Qq_-}\Gamma\left(-\alpha^\Qq_-,\beta^\Qq_-x_-\right)}
		-1.
	\end{aligned}
	\label{eq:kappa-explicit-final}
\end{equation}
This formula is essential because it gives the explicit drift correction needed to make the model risk-neutral.

The same computation yields the characteristic function of the jump mark, and therefore of the log-price, which is what is needed to price vanilla options by Fourier inversion in the calibration step.

\begin{proposition}[Characteristic functions]\label{prop:cf}
	For every $u\in\R$,
	\begin{equation}
		\begin{aligned}
			\varphi_Z^{\Qq}(u):=\E^{\Qq}\big[e^{iuZ}\big]
			={}&p^{\Qq}\,
			\frac{(\beta_+^{\Qq}-iu)^{\alpha_+^{\Qq}}\,
				\Gamma\big(-\alpha_+^{\Qq},(\beta_+^{\Qq}-iu)x_+\big)}
			{(\beta_+^{\Qq})^{\alpha_+^{\Qq}}\,
				\Gamma\big(-\alpha_+^{\Qq},\beta_+^{\Qq}x_+\big)}
			+(1-p^{\Qq})\,
			\frac{(\beta_-^{\Qq}+iu)^{\alpha_-^{\Qq}}\,
				\Gamma\big(-\alpha_-^{\Qq},(\beta_-^{\Qq}+iu)x_-\big)}
			{(\beta_-^{\Qq})^{\alpha_-^{\Qq}}\,
				\Gamma\big(-\alpha_-^{\Qq},\beta_-^{\Qq}x_-\big)},
		\end{aligned}
		\label{eq:cf-Z}
	\end{equation}
	where the powers and $\Gamma(a,\cdot)$ are the principal branches on $\{w\in\mathbb C:\operatorname{Re}w>0\}$. Moreover, under \eqref{eq:finalS}--\eqref{eq:finalV} with deterministic $r$ and $q$,
	\begin{equation}
		\E^{\Qq}\big[e^{iu\log S_T}\big]
		=\varphi_T^{\mathrm{H}}(u)\,
		\exp\Big\{T\lambda^{\Qq}\big(\varphi_Z^{\Qq}(u)-1-iu\,\kappa_Z^{\Qq}\big)\Big\},
		\label{eq:cf-logS}
	\end{equation}
	where $\varphi_T^{\mathrm{H}}$ is the characteristic function of the log-price at time $T$ in the Heston model with parameters $(V_0,\kappa_V^{\Qq},\theta_V^{\Qq},\xi_V,\rho)$, carry $r-q$ and initial value $S_0$.
\end{proposition}

\begin{proof}
	For real $\mathfrak{b}>0$, the substitution $w=\mathfrak{b}x$ gives $\int_{x_+}^\infty x^{-\alpha-1}e^{-\mathfrak{b}x}\,\dd x=\mathfrak{b}^{\alpha}\Gamma(-\alpha,\mathfrak{b}x_+)$. Both sides are analytic in $\mathfrak{b}$ on $\{\operatorname{Re}\mathfrak{b}>0\}$, so the identity extends to $\mathfrak{b}=\beta_+^{\Qq}-iu$; dividing by the normalizing constant gives the first term of \eqref{eq:cf-Z}, and the second term is obtained in the same way with $\mathfrak{b}=\beta_-^{\Qq}+iu$. For \eqref{eq:cf-logS}, It\^o's formula applied to \eqref{eq:finalS} gives
	\[
	\log S_T=\log S_0+\int_0^T\Big(r_t-q_t-\tfrac12V_t\Big)\dd t+\int_0^T\sqrt{V_t}\,\dd W_t^{S,\Qq}
	+\int_0^T\int_E z\,\mu(\dd t,\dd z)-\lambda^{\Qq}\kappa_Z^{\Qq}T .
	\]
	The first three terms form a Heston log-price, the fourth is a compound Poisson variable with characteristic function $\exp\{T\lambda^{\Qq}(\varphi_Z^{\Qq}(u)-1)\}$, and the two are independent under $\Qq$.
\end{proof}

\subsection{A calibration-compatible selection of the pricing measure}

The market is incomplete, so the martingale conditions
\eqref{eq:stockmartcond}--\eqref{eq:volprem} do not identify a unique
risk-neutral measure. Additional criteria are therefore required to select
one pricing measure from the family of equivalent martingale measures.

Several selection principles are available in incomplete markets, including
the minimal martingale measure, the minimal-entropy martingale measure,
Esscher-type transformations, utility-based approaches, and equilibrium
restrictions. Each of these methods introduces an additional economic or
statistical criterion beyond the no-arbitrage requirement.

For the present framework, we deliberately avoid imposing such an additional
selection principle a priori. Instead, we retain the family of equivalent
martingale measures that preserve the TTP--SVJD structure and are compatible
with arbitrage-free pricing. Define
\[
\begin{aligned}
	\mathcal M
	=
	\bigg\{
	\mathbb Q\sim\mathbb P:\;&
	\widetilde S_t
	=
	\exp\!\left(
	-\int_0^t(r_s-q_s)\,ds
	\right)S_t
	\text{ is a }\mathbb Q\text{-local martingale},
	\\
	&\text{and the TTP--SVJD functional form is preserved}
	\bigg\}.
\end{aligned}
\]

Each measure $\mathbb Q\in\mathcal M$ is characterized by a risk-neutral
parameter vector of the form
\[
\Theta^{\mathbb Q}
=
\left(
V_0,
\kappa_V^{\mathbb Q},
\theta_V^{\mathbb Q},
\xi_V,
\rho,
\lambda^{\mathbb Q},
p^{\mathbb Q},
\alpha_+^{\mathbb Q},
\beta_+^{\mathbb Q},
\alpha_-^{\mathbb Q},
\beta_-^{\mathbb Q}
\right),
\]
while the support thresholds $x_+$ and $x_-$ remain fixed under the
equivalent structure-preserving change of measure.

In practical derivative valuation, market information can then be used to
select an economically relevant element of $\mathcal M$. In particular,
liquid option prices provide information on the risk-neutral characteristics
of volatility and jump risk, whereas historical observations under
$\mathbb P$ provide information on the corresponding physical dynamics.
This distinction is consistent with the empirical treatment of
stochastic-volatility jump models, in which risk-adjusted parameters are
inferred from derivative prices rather than deduced from an exact finite
completion of the market \cite{Bates1996,Runggaldier2003,ContTankov2006}.

The resulting measure may therefore be interpreted as a
\emph{calibration-selected equivalent martingale measure}: calibration serves
as an empirical selection mechanism within the admissible family
$\mathcal M$, rather than as a consequence of no-arbitrage itself. This
distinction is important because market incompleteness persists even after
the martingale restrictions have been imposed.

From a practical perspective, the subsequent calibration problem may be
formulated abstractly as the selection of a parameter vector
$\Theta^{\mathbb Q}$ within the admissible risk-neutral parameter set.
Given a collection of liquid derivative prices
$C_1^{\mathrm{mkt}},\ldots,C_n^{\mathrm{mkt}}$, one may consider a criterion of
the generic form
\[
\Theta^{\mathbb Q,*}
\in
\operatorname*{arg\,min}_{\Theta^{\mathbb Q}\in\mathcal A}
\sum_{i=1}^{n}
w_i
\left(
C_i^{\mathrm{model}}(\Theta^{\mathbb Q})
-
C_i^{\mathrm{mkt}}
\right)^2,
\]
where $\mathcal A$ denotes the set of risk-neutral parameters satisfying the
martingale, integrability, and structure-preserving restrictions developed
above, and $w_i>0$ are calibration weights. {Explicitly, in view of Sections~\ref{sec:admissibility} and of condition \eqref{eq:beta-positive-admissibility},
	\[
	\mathcal A=\Big\{\Theta^{\mathbb Q}:\
	\kappa_V^{\mathbb Q}>0,\ \theta_V^{\mathbb Q}>0,\ 2\kappa_V^{\mathbb Q}\theta_V^{\mathbb Q}\geq\xi_V^2,\
	\lambda^{\mathbb Q}>0,\ p^{\mathbb Q}\in(0,1),\
	\alpha_\pm^{\mathbb Q}>0,\ \beta_+^{\mathbb Q}>1,\ \beta_-^{\mathbb Q}>0\Big\},
	\]
	with $(V_0,\xi_V,\rho)$ and $(x_+,x_-)$ inherited from the physical model. For each $\Theta^{\mathbb Q}\in\mathcal A$ the kernels $(\eta^1,\eta^2,Y)$ are uniquely determined by \eqref{eq:eta1}, \eqref{eq:volprem} and \eqref{eq:Yratio}, and the model prices $C_i^{\mathrm{model}}(\Theta^{\mathbb Q})$ of vanilla options can be computed by Fourier inversion from Proposition~\ref{prop:cf}.}

The role of calibration is therefore not to generate an equivalent
martingale measure from the no-arbitrage condition, but to select, using
market information, an economically relevant element from the admissible
family characterized theoretically in this paper. The precise choice of
market instruments, objective function, weighting scheme, numerical
procedure, and regularization method is left to subsequent empirical work.

A detailed empirical calibration lies beyond the scope of the present paper.
The objective here is instead to identify the admissible family of pricing
measures and to provide the stochastic and measure-theoretic structure needed
for a subsequent market-based selection of $\mathbb Q$.

\section{Financial interpretation and numerical illustration of the TTP--SVJD framework}
\label{sec:interpretation}

\subsection{Financial interpretation of the model parameters}

The complete specification naturally separates structural parameters,
physical-measure parameters, and risk-neutral parameters.

The support of the jump distribution is determined by
\begin{equation*}
	E=(-\infty,-x_-]\cup[x_+,\infty),
	\qquad
	x_+>0,\quad x_->0,
\end{equation*}
and we define the structural support block
\begin{equation*}
	\theta_{\mathrm{supp}}
	=
	(x_+,x_-).
\end{equation*}

Because $x_+$ and $x_-$ are interpreted as essential support boundaries,
they are kept common under the equivalent measures $\mathbb P$ and
$\mathbb Q$:
\begin{equation*}
	x_+^{\mathbb P}=x_+^{\mathbb Q}=x_+,
	\qquad
	x_-^{\mathbb P}=x_-^{\mathbb Q}=x_-.
\end{equation*}

For a probability measure
$\mathbb M\in\{\mathbb P,\mathbb Q\}$, the measure-dependent jump
parameters are
\begin{equation*}
	\theta_{\mathrm{jump}}^{\mathbb M}
	=
	\left(
	\lambda^{\mathbb M},
	p^{\mathbb M},
	\alpha_+^{\mathbb M},
	\beta_+^{\mathbb M},
	\alpha_-^{\mathbb M},
	\beta_-^{\mathbb M}
	\right).
\end{equation*}

The jump intensity $\lambda^{\mathbb M}$ controls the frequency of
discontinuous movements. The parameter $p^{\mathbb M}$ determines the
relative weight of positive jumps, while $1-p^{\mathbb M}$ determines the
relative weight of negative jumps. The parameters $\alpha_\pm^{\mathbb M}$
control the Pareto-type shape of the two tails, whereas
$\beta_\pm^{\mathbb M}$ determine their exponential tempering.

The volatility parameters are
\begin{equation*}
	\theta_{\mathrm{vol}}^{\mathbb M}
	=
	\left(
	V_0,
	\kappa_V^{\mathbb M},
	\theta_V^{\mathbb M},
	\xi_V,
	\rho
	\right).
\end{equation*}
The initial variance $V_0$, the volatility-of-variance parameter $\xi_V$,
and the instantaneous correlation $\rho$ are preserved by the equivalent
change of measure, whereas the mean-reversion parameters
$\kappa_V$ and $\theta_V$ may differ between $\mathbb P$ and $\mathbb Q$
through the volatility-risk premium.

Financially, the model parameters can therefore be interpreted through three
main channels:
\[
\text{continuous volatility risk},
\qquad
\text{positive jump risk},
\qquad
\text{negative jump risk}.
\]

The positive jump characteristics
\[
\left(
\lambda^{\mathbb M},
p^{\mathbb M},
\alpha_+^{\mathbb M},
\beta_+^{\mathbb M}
\right)
\]
primarily affect upward discontinuities and therefore the early-redemption
mechanism.

The negative jump characteristics
\[
\left(
\lambda^{\mathbb M},
1-p^{\mathbb M},
\alpha_-^{\mathbb M},
\beta_-^{\mathbb M}
\right)
\]
primarily affect large downward movements, final protection-barrier breaches,
and capital-loss severity.

A lower tempering parameter $\beta_+^{\mathbb M}$ produces a heavier
positive tail, all else equal, whereas a lower
$\beta_-^{\mathbb M}$ produces a heavier negative tail. The stochastic
volatility parameters affect both contractual mechanisms because they change
the dispersion of the underlying throughout the life of the note, including
at the observation dates and at final maturity.

\begin{table}[htbp]
	\centering
	\small
	\caption{Main components of the TTP--SVJD model and their financial and
		actuarial interpretation.}
	\label{tab:model-interpretation}
	\begin{tabular}{p{0.25\textwidth}p{0.31\textwidth}p{0.35\textwidth}}
		\toprule
		Component & Mathematical role & Athena autocall interpretation \\
		\midrule
		
		Stochastic variance
		&
		Time-varying continuous uncertainty
		&
		Path dispersion, smile, leverage and barrier probabilities
		\\
		
		Correlation $\rho$
		&
		Dependence between return and variance shocks
		&
		Equity leverage effect and downside amplification
		\\
		
		Jump intensity $\lambda$
		&
		Frequency of discontinuous moves
		&
		Frequency of sudden barrier-relevant shocks
		\\
		
		Positive TTP tail
		&
		Distribution of positive jump magnitudes
		&
		Early redemption and effective lifetime
		\\
		
		Negative TTP tail
		&
		Distribution of negative jump magnitudes
		&
		Protection breach and capital-loss severity
		\\
		
		Support thresholds $x_+,x_-$
		&
		Boundaries of admissible jump magnitudes
		&
		Structural definition of the two jump regions
		\\
		
		Jump kernel $Y(z)$
		&
		Change of jump compensator from $\mathbb P$ to $\mathbb Q$
		&
		Jump-risk premium and risk-neutral reweighting
		\\
		
		Martingale correction $\kappa_Z^{\mathbb Q}$
		&
		Compensation of average jump effect
		&
		Arbitrage-free risk-neutral consistency
		\\
		
		\bottomrule
	\end{tabular}
\end{table}

\subsection{Why the TTP--SVJD framework is suited to Athena autocalls}

The proposed TTP--SVJD framework is particularly suited to Athena autocalls
for three complementary reasons.

First, it generates complete sample paths rather than only terminal
distributions. This is essential because early redemption is determined at a
finite sequence of contractual observation dates, so the payoff depends on
the evolution of the underlying before final maturity.

Second, stochastic volatility and jumps capture two distinct features of
equity dynamics that are especially relevant for barrier-dependent products.
Stochastic volatility represents time-varying uncertainty, volatility
clustering, smile effects, and return--variance dependence, whereas jumps
allow sudden discontinuous movements that may materially affect the position
of the underlying relative to the contractual barriers
\cite{Bates1996,ContTankov2004}.

Third, the two-tail tempered-Pareto specification allows positive and negative
jump risks to be parameterized separately. As discussed in
Section~\ref{sec:contract}, this distinction reflects the different
contractual roles played by upward and downward extreme movements in the
Athena payoff. It should, however, be interpreted as a first-order economic
decomposition rather than as a general monotonicity result, since both tails,
the compensating drift, and the stochastic-volatility dynamics jointly affect
the probabilities of early redemption and terminal capital loss.

The two-tail specification is therefore not introduced merely to increase
statistical flexibility. Its structure is designed to reflect the asymmetric
contractual exposure of the product while preserving a sufficiently rich
stochastic environment for path-dependent valuation and actuarial risk
assessment.
Moreover, the explicit distinction between the physical and risk-neutral
versions of the model allows the same stochastic architecture to support two
different but complementary analyses: real-world actuarial assessment under
$\Pp$ and arbitrage-free valuation under $\Qq$.
Finally, the distinction between the physical and risk-neutral
parameterizations provides a natural basis for subsequent empirical
implementation. Historical information may be used to characterize the
physical dynamics of volatility and jumps, whereas liquid derivative prices
may be used to identify an economically relevant risk-neutral specification
within the admissible family of equivalent martingale measures. Since the
market is incomplete, the risk-neutral parameters are not uniquely implied by
the physical dynamics and must be selected using additional market
information \cite{Runggaldier2003,ContTankov2006}. This empirical dimension
constitutes a natural extension of the theoretical framework developed here.

\subsection{Numerical illustration}
\label{sec:numerical}

The purpose of this subsection is to provide a stylized numerical illustration
of the mechanisms identified in the theoretical analysis. The parameter values
used below are not obtained from historical estimation or market calibration
and should therefore not be interpreted as an empirical specification of a
particular Athena autocall. Their purpose is to illustrate, within an
admissible parameter configuration, how the distinction between the physical
and risk-neutral measures translates into early-redemption probabilities,
effective lifetime, pricing, and capital-loss risk.

We consider a note with notional and initial underlying level
$
N=S_0=100,
$
a contractual maturity of $T=5$ years, and annual autocall observation dates
$
t_k=k$ for $ k=1,\ldots,4.
$
The autocall and protection levels are set to
$
B_A=1.05,
B_P=0.60,
$
and the accumulated contractual gain is specified as
$
C_k=c\,t_k,
c=0.07.
$
The continuously compounded risk-free and dividend rates are taken to be
constant, with
$
r=0.025$ and $
q=0.
$
The common structural and diffusion parameters are
$
V_0=0.0225,
\xi_V=0.18,
\rho=-0.60,
x_+=x_-=0.07.
$

The remaining parameters under the two probability measures are reported in
Table~\ref{tab:numerical-parameters}.

\begin{table}[htbp]
	\centering
	\small
	\caption{Stylized TTP--SVJD parameters used in the numerical illustration.}
	\label{tab:numerical-parameters}
	\begin{tabular}{lcc}
		\toprule
		Parameter & $\mathbb P$ & $\mathbb Q$\\
		\midrule
		$\kappa_V$ & $2.00$ & $1.80$\\
		$\theta_V$ & $0.0225$ & $0.0300$\\
		$\lambda$ & $0.80$ & $1.00$\\
		$p$ & $0.48$ & $0.38$\\
		$\alpha_+$ & $2.20$ & $2.00$\\
		$\beta_+$ & $6.00$ & $5.00$\\
		$\alpha_-$ & $2.00$ & $1.50$\\
		$\beta_-$ & $5.00$ & $3.50$\\
		\bottomrule
	\end{tabular}
\end{table}

These parameters satisfy the Feller conditions under both measures since
$
2\kappa_V^{\mathbb P}\theta_V^{\mathbb P}
=0.09>\xi_V^2=0.0324,
$
and
$
2\kappa_V^{\mathbb Q}\theta_V^{\mathbb Q}
=0.108>\xi_V^2.
$
Moreover, $\beta_+^{\mathbb Q}=5>1$, so that the strengthened positive-tail
integrability condition imposed in the pricing specification is satisfied.

For the physical dynamics, we use the affine equity-risk-premium
specification introduced in the admissibility analysis,
$
b_t^{\mathbb P}-r
=
a^{\mathbb P}-a^{\mathbb Q}
+
\eta_S V_t,$ $
\eta_S=0.80,
$
where
$
a^{\mathbb M}
=
\lambda^{\mathbb M}\kappa_Z^{\mathbb M}$, $
\mathbb M\in\{\mathbb P,\mathbb Q\}.
$
This choice is consistent with the structure-preserving change of measure
developed above.

\subsubsection{Monte Carlo implementation}

The model is simulated on a daily grid with $\Delta t=1/252$. The CIR
variance process is approximated using a positivity-preserving
full-truncation Euler scheme. Conditional on the variance process, the
continuous component of the log-price is discretized in logarithmic form.
Jump arrivals are generated exactly from the corresponding Poisson
distribution over each time step, while positive and negative jump
magnitudes are sampled directly from their conditional tempered-Pareto
distributions.

The Monte Carlo estimators are constructed from $N_{\mathrm{MC}}$ independent
simulated trajectories of the TTP--SVJD model. For a generic quantity of the
form $\mathbb E^{\mathbb M}[Y]$, the corresponding estimator is the empirical
average
$
\widehat{\mathbb E}^{\,\mathbb M}[Y]
=
\frac{1}{N_{\mathrm{MC}}}
\sum_{i=1}^{N_{\mathrm{MC}}}Y^{(i)}.
$
Event probabilities are estimated in the same way using indicator functions.
For instance,
$
\widehat{\mathbb M}(\tau=t_k)
=
\frac{1}{N_{\mathrm{MC}}}
\sum_{i=1}^{N_{\mathrm{MC}}}
\mathbf 1_{\{\tau^{(i)}=t_k\}},
$
and
$
\widehat{\pi}_L^{\,\mathbb M}
=
\frac{1}{N_{\mathrm{MC}}}
\sum_{i=1}^{N_{\mathrm{MC}}}
\mathbf 1_{\{\tau^{(i)}=\infty,\,
	S_T^{(i)}<H_P\}}.
$
The expected effective lifetime is obtained as the sample mean of
$\widetilde T^{(i)}$, while $\operatorname{VaR}_{0.95}$ is estimated by the
empirical $95\%$ quantile of the simulated loss sample and
$\operatorname{TVaR}_{0.95}$ by the empirical average of the upper $5\%$ tail.
Under $\mathbb Q$, the model price is estimated by the sample mean of the
discounted contractual payoffs.

The early-redemption condition is tested only at the contractual observation
dates $t_1,\ldots,t_4$. For each probability measure
$\mathbb M\in\{\mathbb P,\mathbb Q\}$, the Monte Carlo experiment estimates
$
\mathbb M(\tau=t_k),
\mathbb E^{\mathbb M}[\widetilde T],
\pi_L^{\mathbb M}
=
\mathbb M(\tau=\infty,S_T<H_P),
$
together with
$
\operatorname{VaR}^{\mathbb M}_{0.95}(L),
\operatorname{TVaR}^{\mathbb M}_{0.95}(L).
$
Under $\mathbb Q$, we additionally estimate the model price
$
P_0=\mathbb E^{\mathbb Q}[X].
$

Table~\ref{tab:baseline-mc} reports the results obtained from
$100{,}000$ simulated trajectories under each measure.

\vspace{-0.3em}

\begin{table}[H]
	\centering
	\small
	\caption{Baseline Monte Carlo results under $\mathbb P$ and $\mathbb Q$.}
	\label{tab:baseline-mc}
	\begin{tabular}{lcc}
		\toprule
		Quantity & $\mathbb P$ & $\mathbb Q$\\
		\midrule
		$\mathbb M(\tau=t_1)$ & $0.5387$ & $0.4399$\\
		$\mathbb M(\tau=t_2)$ & $0.1657$ & $0.1401$\\
		$\mathbb M(\tau=t_3)$ & $0.0795$ & $0.0698$\\
		$\mathbb M(\tau=t_4)$ & $0.0480$ & $0.0457$\\
		$\mathbb M(\tau<\infty)$ & $0.8320$ & $0.6955$\\
		$\mathbb E^{\mathbb M}[\widetilde T]$ & $2.1410$ & $2.6347$\\
		$\pi_L^{\mathbb M}$ & $0.0255$ & $0.1094$\\
		$\operatorname{VaR}^{\mathbb M}_{0.95}(L)$ & $0.0000$ & $54.5691$\\
		$\operatorname{TVaR}^{\mathbb M}_{0.95}(L)$ & $25.8321$ & $64.6773$\\
		$P_0$ & --- & $96.7140$\\
		\bottomrule
	\end{tabular}
\end{table}

\vspace{-0.7em}

Several features are worth noting. First, the early-redemption probability is
higher under the physical specification than under the selected risk-neutral
specification, resulting in a shorter expected effective lifetime under
$\mathbb P$. Second, the probability mass assigned to the capital-loss event
is substantially larger under $\mathbb Q$. This should not be interpreted as
a forecast of realized losses; it reflects the risk-neutral reweighting of
downside states embedded in the pricing measure.

The zero value of
$\operatorname{VaR}^{\mathbb P}_{0.95}(L)$ is also informative. Since
$
\pi_L^{\mathbb P}=0.0255<0.05,
$
more than $95\%$ of the physical loss distribution is concentrated at zero.
This is precisely the discrete feature of the loss distribution described in
Proposition~2.1. In contrast,
$\operatorname{TVaR}^{\mathbb P}_{0.95}(L)$ remains strictly positive because
it incorporates the severity of the non-zero losses occurring in the upper
tail.

\subsubsection{Sensitivity to the positive tail}

To assess the early-redemption mechanism, we vary the positive-tail parameters
$\alpha_+$ and $\beta_+$ one at a time, keeping all remaining parameters at
their baseline values. Recall that, all else equal, a lower value of either
parameter corresponds to a heavier positive jump tail.

\begin{figure}[H]
	\centering
	\includegraphics[width=0.8\textwidth]
	{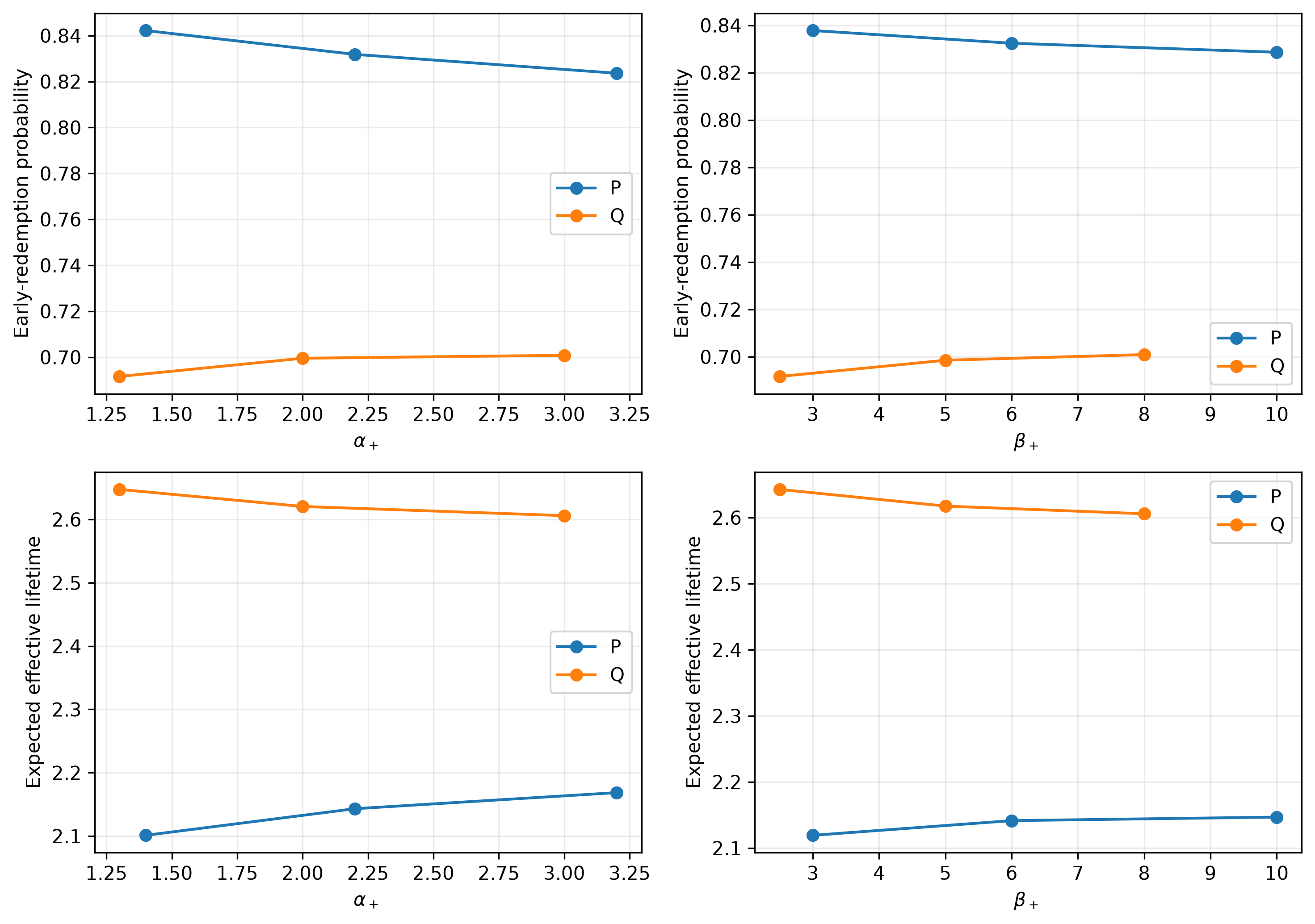}
	\caption{Sensitivity of the total early-redemption probability and expected
		effective lifetime to the positive-tail parameters $\alpha_+$ and $\beta_+$.}
	\label{fig:positive-tail-sensitivity}
\end{figure}

The resulting early-redemption probabilities and expected effective
lifetimes are displayed in Figure~\ref{fig:positive-tail-sensitivity}.

The opposite responses obtained under $\Pp$ and $\Qq$ are particularly
informative for the interpretation of the two-tail specification.

Figure~\ref{fig:positive-tail-sensitivity} reveals a clear measure-dependent
response to changes in the positive-tail parameters. Under $\Pp$, increasing
either $\alpha_+$ or $\beta_+$, and hence progressively tempering the positive
tail, reduces the total early-redemption probability and increases the expected
effective lifetime. Thus, within the physical baseline specification, a heavier
positive tail is associated numerically with more frequent early redemption and
a shorter realized investment horizon. Under $\Qq$, however, the direction is
reversed: increasing $\alpha_+$ or $\beta_+$ produces a moderate increase in
the risk-neutral early-redemption probability and a corresponding decrease in
the expected effective lifetime. This contrast illustrates that the effect of
positive-tail heaviness cannot be inferred from the jump-size distribution
alone. Changes in $\alpha_+$ and $\beta_+$ also modify the jump compensator
and therefore the continuous drift adjustment, while the remaining
measure-specific parameters differ between $\Pp$ and $\Qq$. The numerical
results consequently support the interpretation of the positive tail as an
important driver of the early-redemption mechanism, but not as a source of a
measure-independent monotonic relation.

\subsubsection{Sensitivity to the negative tail}

\begin{figure}[htbp]
	\centering
	\includegraphics[width=0.8\textwidth]
	{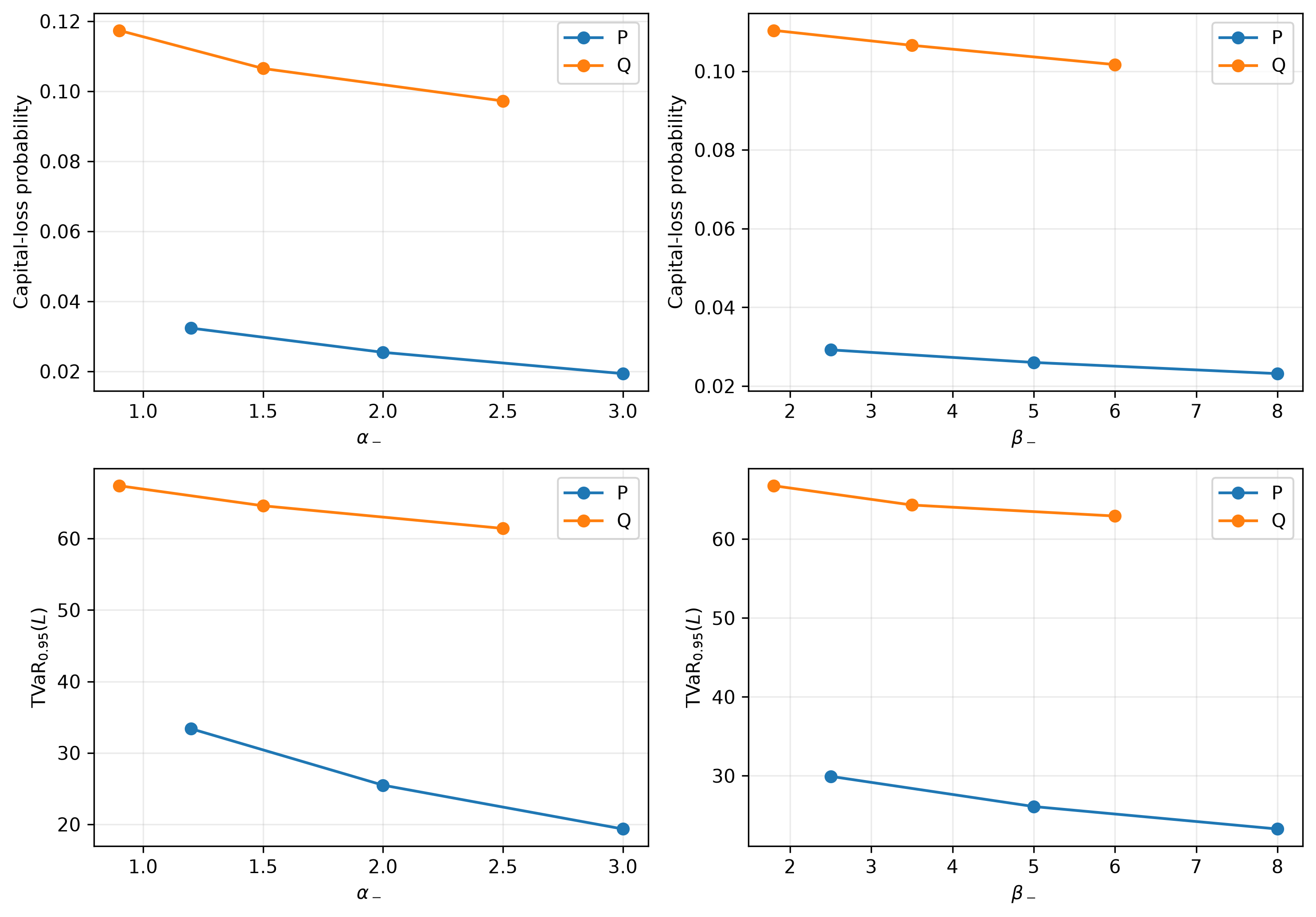}
	\caption{Sensitivity of the capital-loss probability and
		$\operatorname{TVaR}_{0.95}$ to the negative-tail parameters
		$\alpha_-$ and $\beta_-$.}
	\label{fig:negative-tail-sensitivity}
\end{figure}

We next vary $\alpha_-$ and $\beta_-$ one at a time. The corresponding
loss-event probability and Tail Value-at-Risk are reported in
Figure~\ref{fig:negative-tail-sensitivity}.

Figure~\ref{fig:negative-tail-sensitivity} displays a markedly more systematic
pattern than the positive-tail experiment. Under both $\Pp$ and $\Qq$,
increasing either $\alpha_-$ or $\beta_-$, and hence progressively lightening
the negative tail, reduces the probability of capital loss as well as
$\operatorname{TVaR}_{0.95}(L)$. Equivalently, heavier negative tails are
associated, over the parameter ranges considered, with both a higher frequency
of terminal protection-barrier breaches and greater loss severity conditional
on being in the upper tail of the loss distribution.

The effect is particularly pronounced for $\operatorname{TVaR}_{0.95}(L)$
under $\Pp$, which falls substantially as either $\alpha_-$ or $\beta_-$
increases. Under $\Qq$, the same qualitative pattern is observed, although
the level of both the capital-loss probability and the tail-loss measure
remains systematically higher than under $\Pp$. This difference reflects the
risk-neutral reweighting of adverse states and should not be interpreted as a
forecast of realized loss frequencies.

These results provide numerical support for the contractual interpretation
developed in Section~\ref{sec:contract}: the negative tail plays a direct role
in the protection-barrier and capital-loss mechanism. The observed monotonic
pattern is, however, specific to the present stylized parameter configuration
and should not be interpreted as a general comparative-statics theorem for the
full TTP--SVJD model.

These numerical experiments should be viewed as an illustration of the
mechanisms developed theoretically in the preceding sections rather than as
an empirical calibration exercise. A market-based estimation of the physical
and risk-neutral parameter vectors, together with a detailed calibration
study, is left for subsequent work.

\section{Conclusion and empirical perspective}
\label{sec:conclusion}

This paper develops a unified stochastic, pricing, and actuarial framework for
Athena autocallable structured notes. The starting point is that an Athena
autocall is not merely a derivative-pricing problem. Its contractual structure
combines path dependence, discrete early-redemption decisions, a stochastic
effective lifetime, and a conditional exposure to capital loss. These features
naturally call for an analysis that distinguishes the mechanisms governing
early termination from those governing severe downside outcomes, while also
maintaining a clear separation between physical and risk-neutral assessments.

The first contribution of the paper is to formalize the contractual structure
of the product in a filtered setting and to identify the main actuarial
quantities associated with it. Early redemption is represented through a
discrete stopping time, the realized investment horizon through an effective
lifetime, and downside exposure through a capital-loss variable. This
formulation makes explicit the distinction between contractual maturity and
realized economic maturity and leads naturally to the analysis of
early-redemption probabilities, effective-lifetime distributions, loss
probabilities, and tail-risk measures such as VaR and TVaR.

The second contribution is the construction of the TTP--SVJD model jointly
under the physical measure $\mathbb P$ and the pricing measure $\mathbb Q$.
Rather than postulating the risk-neutral dynamics independently, the paper
starts from the physical specification and constructs a family of equivalent
martingale measures through an explicit transformation of the Brownian drifts
and the compensator of the marked jump process. This approach clarifies the
respective roles of physical and risk-neutral parameters and identifies which
structural characteristics of the model are preserved under an equivalent
change of measure.

A central consequence of this construction is the incompleteness of the
TTP--SVJD market. Stochastic volatility introduces an additional continuous
source of risk, while the continuously distributed jump marks generate an
infinite-dimensional jump-risk component. Consequently, no-arbitrage alone
does not determine a unique pricing measure. The paper therefore characterizes
an admissible family of equivalent martingale measures preserving the
TTP--SVJD structure, within which an economically relevant pricing
specification may subsequently be selected using additional market
information. In this setting, calibration should be understood as a mechanism
for selecting a risk-neutral specification within the admissible family rather
than as a direct consequence of the no-arbitrage condition.

The third contribution concerns the interpretation of asymmetric jump tails.
The contractual structure suggests a natural first-order distinction between
the positive and negative tails. Positive extreme movements are directly
associated with the early-redemption and effective-lifetime mechanism, whereas
negative extreme movements are directly associated with protection-barrier
breaches and capital-loss severity. This distinction should not, however, be
interpreted as a general monotonicity statement. Changes in the tail parameters
also modify the jump compensator and therefore the continuous drift between
jumps, while both tails and the stochastic-volatility dynamics jointly affect
the path of the underlying. The two-tail tempered-Pareto specification is thus
motivated not merely by statistical flexibility, but by the asymmetric
contractual roles of upward and downward extreme movements.

The fourth contribution is a stylized Monte Carlo illustration of these
mechanisms under both $\mathbb P$ and $\mathbb Q$. The numerical experiment
quantifies early-redemption probabilities
$\mathbb M(\tau=t_k)$, expected effective lifetime
$\mathbb E^{\mathbb M}[\widetilde T]$, capital-loss probability
$\pi_L^{\mathbb M}$, and the associated VaR and TVaR measures, while the
risk-neutral simulation additionally provides the model price. The baseline
results highlight substantial differences between physical and risk-neutral
assessments, particularly in the weighting of downside states.
The sensitivity analysis further clarifies the economic role of the two jump
tails. For the positive tail, variations in $\alpha_+$ and $\beta_+$ produce
different responses under $\mathbb P$ and $\mathbb Q$, confirming that the
effect of tail heaviness on early redemption cannot in general be inferred
from the jump-size distribution alone. By contrast, over the stylized
parameter ranges considered, heavier negative tails are associated under both
measures with higher capital-loss probabilities and larger
$\operatorname{TVaR}_{0.95}$ values. These numerical patterns support the
contractual interpretation of the two-tail specification, while remaining
specific to the parameter configuration considered rather than constituting
general comparative-statics results.
The distinction between $\mathbb P$ and $\mathbb Q$ remains fundamental
throughout this analysis. Real-world early-redemption probabilities,
effective-lifetime distributions, and capital-loss distributions are naturally
assessed under the physical measure, whereas arbitrage-free valuation relies
on the pricing measure. Risk-neutral loss probabilities and tail-risk
quantities therefore reflect the market valuation of adverse states and should
not be interpreted as forecasts of realized investor outcomes. Maintaining
this distinction provides a coherent framework in which pricing and actuarial
risk analysis can be studied within the same stochastic architecture without
confounding their respective interpretations.
The numerical analysis presented here is deliberately illustrative rather than
empirical. A natural next step is to estimate the physical dynamics from
historical data and to select the risk-neutral specification using liquid
derivative prices. Such an empirical implementation would permit a detailed
assessment of volatility-risk and jump-risk premia and of the extent to which
the transition from $\mathbb P$ to $\mathbb Q$ modifies valuation,
early-redemption behaviour, effective lifetime, and extreme capital-loss
exposure. It would also provide a natural setting for investigating the
stability of the sensitivity patterns documented in the present stylized
experiments.

Overall, the paper establishes a coherent link between the contractual
structure of Athena autocalls, the stochastic dynamics of their underlying
risk factors, the incompleteness of the associated market, the selection of
risk-neutral dynamics, and the actuarial interpretation of asymmetric tail
risk. The resulting TTP--SVJD framework is sufficiently explicit to support
both numerical implementation and subsequent market-based calibration while
preserving the essential distinction between physical and risk-neutral
quantities. In this setting, upward and downward tail risks are not merely
statistical features of the return distribution; they correspond to distinct,
although interacting, economic mechanisms embedded directly in the contract.

\section*{Disclosure statement}
No potential conflict of interest was reported by the authors.

\section*{Funding}
No funding was received.

\end{document}